\documentclass[12pt]{article}

\usepackage[utf8]{inputenc}
\usepackage[T1]{fontenc}
\usepackage[a4paper, margin=2.5cm]{geometry}
\usepackage{setspace}
\usepackage{amsmath}
\usepackage{booktabs}
\usepackage{threeparttable}
\usepackage{graphicx}
\usepackage{subcaption}
\usepackage[section]{placeins}  
\usepackage{natbib}
\usepackage{textcomp}
\usepackage[colorlinks=true, linkcolor=blue, citecolor=blue, urlcolor=blue]{hyperref}
\usepackage{comment}

\usepackage{titlesec}
\titleformat{\section}{\normalfont\bfseries\fontsize{14}{17}\selectfont}{}{0pt}{}
\titleformat{\subsection}{\normalfont\bfseries\fontsize{12}{14}\selectfont}{}{0pt}{}
\titleformat{\subsubsection}{\normalfont\itshape\fontsize{12}{14}\selectfont}{}{0pt}{}
\newcommand{\secref}[1]{the \nameref{#1} section}
\newcommand{\Secref}[1]{The \nameref{#1} section}

\providecommand{\anonymous}{0}
\ifnum\anonymous=1
\title{Taking It to Heart: Calibration, Predictive Validity, and the Revision of Survival Expectations after a Cardiovascular Event}
\author{}
\else
\title{Taking It to Heart: Calibration, Predictive Validity, and the Revision of Survival Expectations after a Cardiovascular Event}
\author{Nadja van 't Hoff\thanks{Assistant Professor, Quantitative Economics Section, University of Amsterdam.}
 \and Seetha Menon\thanks{Associate Professor, Department of Economics, University of Southern Denmark. Corresponding author: \href{mailto:smr@sam.sdu.dk}{smr@sam.sdu.dk}.}}
\fi
\date{}

\begin{document}

\maketitle

\begin{abstract}
\noindent 
Women outlive men in every European country, yet at older ages they report worse health. We show that this health-survival paradox extends to survival beliefs. The Survey of Health, Ageing and Retirement in Europe (28 countries, 2004--2022) asks respondents the chance, from 0 to 100, of living to a target age. Life tables put women's chances of reaching these ages nine percentage points above men's, yet men state 63\% on average and women 61\%. Women's stated expectations fall 10 points short of their life-table chances while men's are close, and the shortfall is largest where women's survival advantage is largest: across 26 countries it widens one-for-one with the national sex gap in survival. Cohort life tables, incorporating projected mortality improvements, leave this pattern unchanged. These beliefs carry real information: respondents who state a 10-point higher chance face a 7\% lower hazard of dying during the panel, holding health constant. Using the plausibly random timing of a first heart attack or stroke in a difference-in-differences design, we show that the shock lowers men's stated chances by about five points, with no recovery over the six to twelve years observed, while the estimate for women is small and indistinguishable from zero.
\end{abstract}


\clearpage

\section{Introduction}\label{sec:intro}

Women outlive men in every country of Europe, and the gap is widest at ages 60 and above \citep{Zarulli2021}. At age 50, remaining life expectancy is about three years longer for women in the Netherlands and more than seven years longer in the Baltic states (period life tables for 2019; \citealp{HMD2026}). Yet at older ages women report more disabling conditions and more difficulty with everyday activities than men, even as men report more heart disease \citep{scheel2020cross, crimmins2011gender}. Demographers call this the health--survival paradox: women feel worse but live longer.

Survival beliefs matter because they influence individual economic actions. When to retire, how fast to spend down savings, whether to buy an annuity: each depends on how long a person expects to live, and behaviour follows the expectation rather than the actuarial reality \citep{Hamermesh1985, Salm2010, ODeaSturrock2023}. Several ageing surveys have therefore asked respondents directly: what is the chance, from 0 to 100, that you will live to age 75, or 80, or 85? An extensive literature has examined if individual survival expectations can be elicited and carry meaningful information. They move as expected with known risks such as smoking \citep{HurdMcGarry1995}, and they predict mortality: respondents who report lower survival expectations are more likely to die over the following years, even conditional on age and objective health \citep{HurdMcGarry2002}. One finding recurs in every survey and country examined: compared with the survival probabilities in official life tables, women understate their chances substantially more than men \citep{HurdMcGarry1995, Hurd2009, DelavandeLeeMenon2017, KutluKalwij2017, PhilipovScherbov2020}. The reasons why women consistently report survival expectations below their life-table probabilities are less understood. \citet{Perozek2008} posed this question directly: constructing life tables from the survival chances that respondents to the US Health and Retirement Study (HRS) stated in 1992, she found that women's implied survival fell well short of the official forecasts, and asked whether the discrepancy reflects error in the expectations or information not yet in the forecasts. The question has remained open since.

We study three properties of survival expectations: calibration, how they compare with actuarial benchmarks; predictive validity, whether they forecast mortality; and responsiveness, how they change after a health shock. Our first result, on calibration, shows that the source of this pattern is the actuarial benchmark, not the stated expectations. Sex-specific life tables from the Human Mortality Database put a woman's probability of reaching the SHARE target ages about nine percentage points above a man's, and about thirteen points above a man's of the same age in the same country. If stated beliefs reflected these odds, women's survival expectations would be well above men's. In eight waves of the Survey of Health, Ageing and Retirement in Europe (SHARE, 2004--2022, 28 countries; \citealp{BorschSupan2013, BorschSupan2024}), they are slightly below: men state 63.2 on average, women 61.2. We call the difference between a stated expectation and the life-table chance the calibration gap. Women's stated expectations therefore fall 10 percentage points below their life-table chances, while men's are close to theirs. The gap arises because the actuarial benchmark differs by sex while the stated expectations do not. If women's survival expectations fail to incorporate their survival advantage, the female calibration gap should be large where the advantage is large and small where it is small, point for point. We find that it is: across the twenty-six countries the Human Mortality Database covers, a regression of the female--male difference in calibration gaps on the national sex difference in survival delivers a slope of $-0.86$ (standard error 0.18), where complete failure to incorporate the advantage predicts $-1$. Since the gap is the stated expectation minus the benchmark, a slope this close to $-1$ means that the sex difference in the stated expectations themselves barely moves with the actuarial gap. Stated survival expectations carry little of the sex difference in actual survival.

One reading of this pattern is that the survey responses do not measure beliefs at all. Respondents cluster on 50 and other round numbers, and may place their responses near the middle of the percentage scale regardless of their true chances; identical reporting habits applied to different actual probabilities would then produce the calibration gap on their own \citep{Comerford2021}. If so, the gap would reflect how people fill in surveys rather than what women expect. Our second and third results argue against that. On predictive validity, the responses carry real information: holding age, education, income, and measured health constant, respondents who state a 10-percentage-point higher chance face a 7\% lower hazard of dying during the panel, and a 12\% lower hazard of dying of cardiovascular causes. On responsiveness, we find that a first cardiovascular shock lowers men's survival expectations, and the fall persists for up to twelve years after the shock.

To study responsiveness we use a causal design: our shock is a first heart attack or stroke, which we refer to as a cardiovascular disease (CVD) shock. Estimating its effect on survival expectations is challenging, because people who suffer heart attacks differ from people who never do, in ways surveys only partly record. We therefore compare only respondents who all eventually experience the event, and exploit the timing of the event: amongst individuals with no prior cardiovascular history and low measured risk, whether the first event arrives in 2011 or in 2013 is plausibly a matter of chance. The stated expectations of respondents who have already experienced the event are compared with those of respondents who experience it later, separately by sex, using the staggered difference-in-differences estimator of \citet{CallawaySantAnna2021}. One complication is the survey instrument itself: SHARE raises the target age as respondents grow older, so part of any within-person change in the responses is mechanical. \Secref{sec:ident} explains how this contamination enters the estimates, and \secref{sec:target} shows that the estimates are robust to it.

A first cardiovascular event lowers men's stated chance of reaching the target age by about five percentage points, about 8\% of the pre-event average, while the estimate for women is small and not distinguishable from zero. Treated and control respondents show no differences before the event, supporting the assumption of parallel trends, and the fall for men shows no sign of recovery over the six to twelve years we observe. The revision differs by sex. The gender difference of 4.5 percentage points (standard error 2.7) falls short of conventional significance in the main specification, and becomes significant when we condition on pre-shock health or on country. A comparison using a first cancer diagnosis gives a smaller revision that is similar for men and women, at about four and three points.

The paper contributes to three bodies of work. A demographic literature evaluates subjective survival expectations as measurement: their accuracy, their information content, and their use in forecasting \citep{HurdMcGarry1995, Perozek2008, Elder2013, PalloniNovak2016, PhilipovScherbov2020, Badolato2026}. A second literature studies how beliefs change after health events, mostly in the US Health and Retirement Study \citep{SmithTaylorSloan2001, Khwaja2006, Darden2017}, with European evidence in SHARE \citep{Biro2013}. The closest antecedent is \citet{TrevisanZantomio2016}, a study of labour supply in which the fall in perceived life expectancy after a health shock is shown for employed respondents only, at the wave following the shock, with cancer, heart attack, and stroke pooled into one event. Two-thirds of the women in their treated sample had cancer while almost three-fifths of the men had a cardiovascular event, so a comparison of men and women there mixes diseases with sexes; separating the two shocks lets us test the gender comparison within each disease. A third literature documents the systematic gap between stated beliefs and life-table probabilities across age and horizon \citep{Wu2015, Grevenbrock2021}.

We extend this literature in three ways. First, we locate the source of the female calibration gap. That women understate their survival relative to life tables is documented in every survey examined, in the HRS, in Dutch administrative-linked data, and in nine SHARE countries \citep{HurdMcGarry1995, KutluKalwij2017, PhilipovScherbov2020}; where the understatement comes from is not. Each of these studies documents the gap within a single population, where the sex difference in survival takes one value. We leverage the variation across twenty-six countries, where the female survival advantage at age 50 ranges from three to more than seven years, to test where the gap comes from: the female--male difference in calibration gaps widens almost one-for-one with the national sex difference in survival, while the sex difference in stated expectations barely moves with it. The result holds against cohort as well as period life tables, which the existing calibration literature does not check. Second, we estimate the revision of survival expectations after a first heart attack or stroke with a staggered difference-in-differences design, separately by sex. The existing causal evidence pools heart attack, stroke and cancer into one event, covers employed respondents only, and follows them to the next wave \citep{TrevisanZantomio2016}; the HRS studies of belief change after a diagnosis do not compare men and women \citep{SmithTaylorSloan2001, Khwaja2006}. Our sample is not limited to employed respondents but includes all respondents regardless of labour-force status, our window extends to twelve years, and we find that the revision differs by sex for the cardiovascular shock and not for cancer: men lower their survival expectations after a first heart attack or stroke and women do not, while both lower them after a cancer diagnosis. Third, we document how the moving target age enters panel estimates of belief change. The horizon of the survival question moves within person as respondents age; we argue that it enters the estimates through an age covariate measured at each respondent's own event time, and we show that conditioning on year of birth, which is measured at a common calendar date for everyone, removes the imbalance in target-age bands between treated and control respondents.

Our results have important implications for both economics and demography. European pension reforms ask both sexes to work longer and to fund longer retirements themselves. A population that does not expect its own longevity saves too little \citep{Groneck2016, ODeaSturrock2023}. Older women in Europe, the population we study, have the longest remaining life expectancy. If policy is increasingly framed in terms of expected remaining years rather than chronological age, then understanding whose subjective expectations align with remaining life expectancy, and whose do not, is an important demographic question. Our results also carry an implication for panel studies of belief change in any survey whose elicitation target moves with age: the age covariate must be measured at a common calendar date, which year of birth provides, or the moving horizon enters the estimates as a revision.

The rest of this paper is organised as follows. \Secref{sec:data} describes the data, the analytical sample, and the outcome. \Secref{sec:ident} outlines our empirical strategy. The \nameref{sec:calib} and \nameref{sec:valid} sections report the calibration and predictive-validity results. The Results section reports the causal effect of the shock on survival expectations and our treatment of the moving target age. The cancer comparison section reports the cancer comparison, and \secref{sec:concl} concludes.

\section{Data}\label{sec:data}

We use eight regular waves of SHARE, Release 9.0.0 \citep{BorschSupan2013, BorschSupan2024}: Waves 1, 2, 4, 5, 6, 7, 8, and 9, fielded between 2004 and 2022 across 28 countries, including Israel. SHARE is an ex-ante harmonised panel of individuals aged 50 and older, re-interviewed every two to four years. We exclude Wave 3, a retrospective life-history wave that omits the expectations and physical-health modules on which our outcome and treatment depend. In Wave 4 the expectations module was asked only of respondents interviewed for the first time, so the survival expectation is missing for most re-interviewed respondents in that wave.

\FloatBarrier
\subsection{Analytical Sample}\label{sec:sample}

The treatment is a first self-reported cardiovascular event: the first wave in which the respondent reports a heart attack (covering myocardial infarction and cardiac arrest) or a stroke. First onsets of these conditions have an established record in economics as plausibly unanticipated acute shocks \citep{TrevisanZantomio2016, Fadlon2019, vantHoff2026}. For Denmark, where SHARE respondents can be linked to hospital registers, self-reports and registry records agree on cardiovascular disease for about 80\% of men and up to 90\% of women, and the registry-defined shock gives estimates of the same sign, though imprecise (Appendix~\ref{app:danish}). To make treated and control respondents more comparable, we restrict the sample to the ever-treated population, respondents who experience an event at some point during the panel, and retain only individuals with a low pre-event score on a SHARE analogue of the CHA2DS2-VASc cardiovascular risk index,\footnote{The CHA2DS2-VASc score is a clinical index of cardiovascular risk that assigns points for congestive heart failure, hypertension, age 65--74 (one point) or 75 and above (two points), diabetes, a prior stroke or transient ischaemic attack (two points), vascular disease, and female sex. Our SHARE analogue assigns one point each for self-reported hypertension and diabetes and for age 65--74, and two points for age 75 and above; we retain respondents with a score below two.} so that the timing of the event is plausibly orthogonal to underlying risk.

We keep respondents aged 50 or older who are observed in at least two waves. We drop those already reporting CVD at their first observed wave, who have no observable pre-shock period. We drop the small number reporting both a heart attack and a stroke at any point during their observed waves, since the cumulative wording of the question does not reveal which event came first. We require at least one observation before and one at or after the shock wave, and we hold constant education and household type at their pre-shock values in post-shock waves, since both can respond to the shock. Finally, because the calibration, predictive-validity, and responsiveness analyses all condition on a belief held before the shock, we require at least one valid pre-shock measurement of the survival expectation. The resulting analytical sample contains 4,796 respondents (2,557 men, 2,239 women) contributing 21,594 person-wave observations. The estimator identifies the causal effect from the subset of these person-waves in which a treated cohort and its not-yet-treated control group are both observed: 11,918 person-waves contributed by 1,799 men and 1,588 women. This estimation sample closely resembles the analytical sample: the composition of shocks is unchanged, age, partnership, education, smoking and pre-shock health are within a percentage point or two of the analytical-sample values, and household income is somewhat higher.

Heart attacks account for roughly four-fifths of events for both genders (79.9\% of men's and 80.3\% of women's; $\chi^{2}$ $p = 0.70$). Table~\ref{tab:baseline} in Appendix~\ref{app:addtables} reports baseline characteristics by gender.

\FloatBarrier
\subsection{Outcome}\label{sec:outcome}

The outcome is the subjective survival expectation from the SHARE expectations module. The question reads: ``What are the chances that you will live to be age $[T]$ or more?'', answered in integer percentage points from 0 to 100. The target age $T$ is set by the questionnaire as a step function of current age: 75 for respondents under 65, 80 from 65, 85 from 70, and so on. When a respondent ages into the next band between waves, the elicited horizon steps up by five years. As a result, a within-person change in the stated expectation mixes genuine belief updating with a mechanical response to the new target. The sensitivity of stated probabilities to the target age is a documented regularity of these questions \citep{Wu2015}, and the stepping design is shared by other European panels \citep{KutluKalwij2017}. 58\% of respondents cross at least one band during the panel. \Secref{sec:target} shows that the causal estimates are robust to it.

The pre-shock mean of the survival expectation is 67.6 percentage points for men and 65.8 for women; the post-shock mean is 60.3 and 59.1. These descriptive differences confound the shock with calendar-time trends, ageing and the moving target age; the causal counterparts are reported in the Results section.

\section{Empirical Strategy}\label{sec:ident}

We study three properties of survival expectations. First, calibration: how stated expectations compare with sex-specific actuarial benchmarks before the shock (\secref{sec:calib}). Second, predictive validity: whether the pre-shock expectation forecasts subsequent mortality (\secref{sec:valid}). Third, responsiveness: how the expectation updates in response to an unexpected adverse health shock (the Results section).

While the first two properties of calibration and predictive validity are descriptive, the third requires a causal design, which the rest of this section describes. Our outcome of interest is the gender-specific causal effect of a first cardiovascular event on the subjective survival expectation. We identify it with the \citet{CallawaySantAnna2021} group-time framework: for each treatment cohort (the wave of the first event) and each period, the effect is estimated by a doubly robust comparison of the treated cohort with all respondents of the same gender who are not yet treated at that period. The aggregate estimates average the cohort-period effects over all post-shock periods, weighting each cohort by its size and number of post-shock periods; the event studies display event times $-3$ to $+3$. The estimand is the average treatment effect on the treated (ATT) for the ever-treated, low-risk population that defines our analytical sample. The design follows current practice for staggered adoption \citep{Roth2023}. We do not report two-way fixed-effects estimates, as under staggered timing with dynamic effects their implicit comparisons use already-treated units as controls, with weights that can turn negative \citep{GoodmanBacon2021, SunAbraham2021}.

The estimator conditions on year of birth, education (ISCED-97), and the inverse hyperbolic sine of household income, the latter two measured before the shock. Because SHARE waves are unevenly spaced, a respondent's nearest pre-shock observation is not always exactly one wave before the shock; we anchor education and income at the nearest available pre-shock wave. This recovers about a quarter of the sample that a strict $t = -1$ rule would discard. We condition on year of birth rather than on age at the respondent's own event time $-1$. Age at event time $-1$ is measured just before the shock for a treated respondent, but at a later calendar date for a not-yet-treated control. Conditioning on it therefore matches each treated respondent to controls who are younger at the time the two are compared and who have crossed fewer target-age bands, so that part of the mechanical response to the moving target age described in \secref{sec:outcome} is read as a revision. Year of birth is measured at the same date for everyone and avoids this; \secref{sec:target} verifies that treated and control respondents cross the same number of target-age bands under this choice.

The key assumptions are no anticipation and random treatment timing. Random timing is plausible because treated and not-yet-treated respondents are drawn from the same underlying population of individuals who have a low risk of CVD and eventually experience it; they differ only in the timing of the event. Random timing is sufficient for identification but not necessary: if it fails, identification rests on the weaker requirement of parallel trends between earlier- and later-treated respondents. Neither assumption is directly testable, but the pre-treatment estimates speak to both: dynamic ATTs at event times $-3$ and $-2$ are small and statistically indistinguishable from zero for both genders in the main results and in the cancer comparison. Flat pre-treatment estimates do not establish parallel trends in the post-treatment period \citep{Roth2023}, so we read them as supportive rather than conclusive. Estimation is run separately by gender throughout, which allows the propensity and outcome models to differ freely between men and women. Because the dynamic estimates are built cohort by cohort, they are also free of the contamination that can manufacture spurious pre-trends in two-way fixed-effects event studies \citep{SunAbraham2021}.\footnote{AI-assisted tools were used in preparing this paper. Claude Fable 5 (Anthropic), the model available from June 2026, and its successor Claude Fable 5.1, accessed interactively through the Claude application and Claude Code between June and November 2026, supported drafting and editing, coding, \LaTeX{} typesetting, and checking citations against their sources, under the authors' direction. Interactive use involves no single reusable prompt. The authors retain full responsibility for the decisions, interpretations and final content of the manuscript.}

\section{Calibration at Baseline}\label{sec:calib}

For each person-wave we compute a signed calibration gap, the stated probability minus the life-table probability of the same event (surviving from current age to the elicited target age), using the Human Mortality Database period life table for the respondent's sex, country, and interview year \citep{HMD2026}. We freeze the benchmark at 2019 for interviews from 2020 onward, to avoid confounding with COVID related variation in mortality. Benchmarking SHARE expectations against HMD life tables follows established practice \citep{PostHanewald2013}. Cyprus, Malta, and Romania are not in the HMD and are dropped from this sub-analysis. Because calibration is a property of the population and not of the ever-treated sample, we compute the gap for all SHARE respondents aged 50 or older with a valid expectation and target age at their first such interview, 136,754 respondents in 26 countries, weighted with SHARE's calibrated cross-sectional weights. For comparison, we also report the gap for the ever-treated analytical sample at its latest pre-shock observation, which covers 4,708 of the 4,796 analytical respondents (Appendix Table~\ref{tab:calib_full}).

Formally, for each respondent, the calibration gap is the stated chance of survival minus an actuarial benchmark, the latter being the life-table probability of surviving from the current age to the target age named in the question:
\[
\text{calibration gap} \;=\; \text{stated chance of survival} \;-\; 100 \times \frac{\ell(a^{*})}{\ell(a)}
\]
where $\ell(a)$ is the number of life-table survivors at the current age $a$, $\ell(a^{*})$ the survivors at the target age $a^{*}$ named in the question, and the ratio, the conditional probability of surviving from $a$ to $a^{*}$, is read from the period life table for the respondent's sex, country, and interview year. Multiplying by 100 places the benchmark on the same 0-to-100 scale as the stated chance, so the gap is in percentage points: a positive gap means the respondent is optimistic relative to the life table, a negative gap means the respondent is pessimistic.

Table~\ref{tab:calib} presents the gap. Men are well calibrated on average: a mean gap of $+0.7$ percentage points, a median of $+2.9$, and a near even split between optimists and pessimists (54\% vs 46\%). Women under-estimate their survival by 10.3 percentage points on average, and only 38\% are above their benchmark. The source of the difference is not the stated beliefs, which are nearly identical across genders (63.2 vs 61.2), but the benchmark: women's actuarial probability of reaching the same targets is 9 percentage points higher (71.5 vs 62.5), and their stated beliefs do not reflect this advantage. Within age band and country the stated beliefs differ by 0.1 points (SE 0.5) while the benchmarks differ by 12.7, so the composition-adjusted gender difference in calibration gaps is 12.9 points (Appendix Table~\ref{tab:calib_full_adjusted}). The ever-treated analytical sample, at its latest pre-shock observation, shows the same pattern at a lower level: a mean gap of $-1.6$ for men and $-16.2$ for women (Appendix Table~\ref{tab:calib_full}). The regularity itself is well documented: in the first wave of the HRS, where stated survival chances differed across genders by 4 percentage points while the life-table values differed by 15 \citep{HurdMcGarry1995}, in Dutch data linked to administrative mortality \citep{KutluKalwij2017}, and in nine SHARE countries, where the gender difference in subjective life expectancy is close to zero while the actual difference is about three years \citep{PhilipovScherbov2020}. Our contribution to this evidence is to establish the regularity for the whole SHARE population in twenty-six countries, to trace it to the benchmark rather than to the stated beliefs, and to show below that it moves across countries with the national sex difference in survival and survives the switch to cohort life tables.

\begin{table}[htbp]
\centering
\caption{Calibration of survival expectations against sex-specific HMD life tables, SHARE respondents aged 50 and older}
\label{tab:calib}
\begin{threeparttable}
\begin{tabular}{lrr}
\toprule
 & Men & Women \\
\midrule
Stated expectation, mean & 63.16 & 61.19 \\
Life-table benchmark, mean & 62.47 & 71.46 \\
Calibration (pp), mean & 0.70 & -10.27 \\
\quad SD        & 29.08 & 29.68 \\
\quad median      & 2.91 & -7.74 \\
Share optimistic (calib $>$ 0), \% & 53.9 & 37.9 \\
N (respondents) & 61,717 & 75,037 \\
\midrule
\multicolumn{3}{l}{\emph{Mean calibration by age band:}} \\
\quad 50-54 & -2.71 & -14.73 \\
\quad 55-59 & -3.68 & -15.59 \\
\quad 60-64 & -6.99 & -18.54 \\
\quad 65-69 & -4.11 & -18.36 \\
\quad 70-74 & 7.73 & -9.99 \\
\quad 75-79 & 18.50 & 1.38 \\
\quad 80+ & 28.96 & 19.79 \\
\bottomrule
\end{tabular}
\begin{tablenotes}\footnotesize
\item Notes: One row per respondent at the first interview
with a valid expectation and target age, SHARE Waves 1, 2 and
4--9, respondents aged 50 or older; weighted with the SHARE
calibrated cross-sectional individual weight of that wave.
Calibration $=$ stated probability of reaching
the SHARE target age minus the life-table probability of the
same event (sex $\times$ country $\times$ year period life
table, HMD; benchmark year frozen at 2019 for interviews from
2020 onward; Israel uses its latest available table, 2016).
Cyprus, Malta and Romania are not in the HMD and are excluded
from the calibration arm only. Positive values $=$ optimism
relative to the life table. The gender difference in the mean
gap is $-10.97$ (SE 0.31). Unweighted: $+2.98$ for men and
$-9.27$ for women. The analytical sample at its latest pre-shock
observation: $-1.59$ for men and $-16.24$ for women
(Appendix Table~\ref{tab:calib_full}).
\end{tablenotes}
\end{threeparttable}
\end{table}

\begin{figure}[htbp]
\centering
\includegraphics[width=0.85\textwidth]{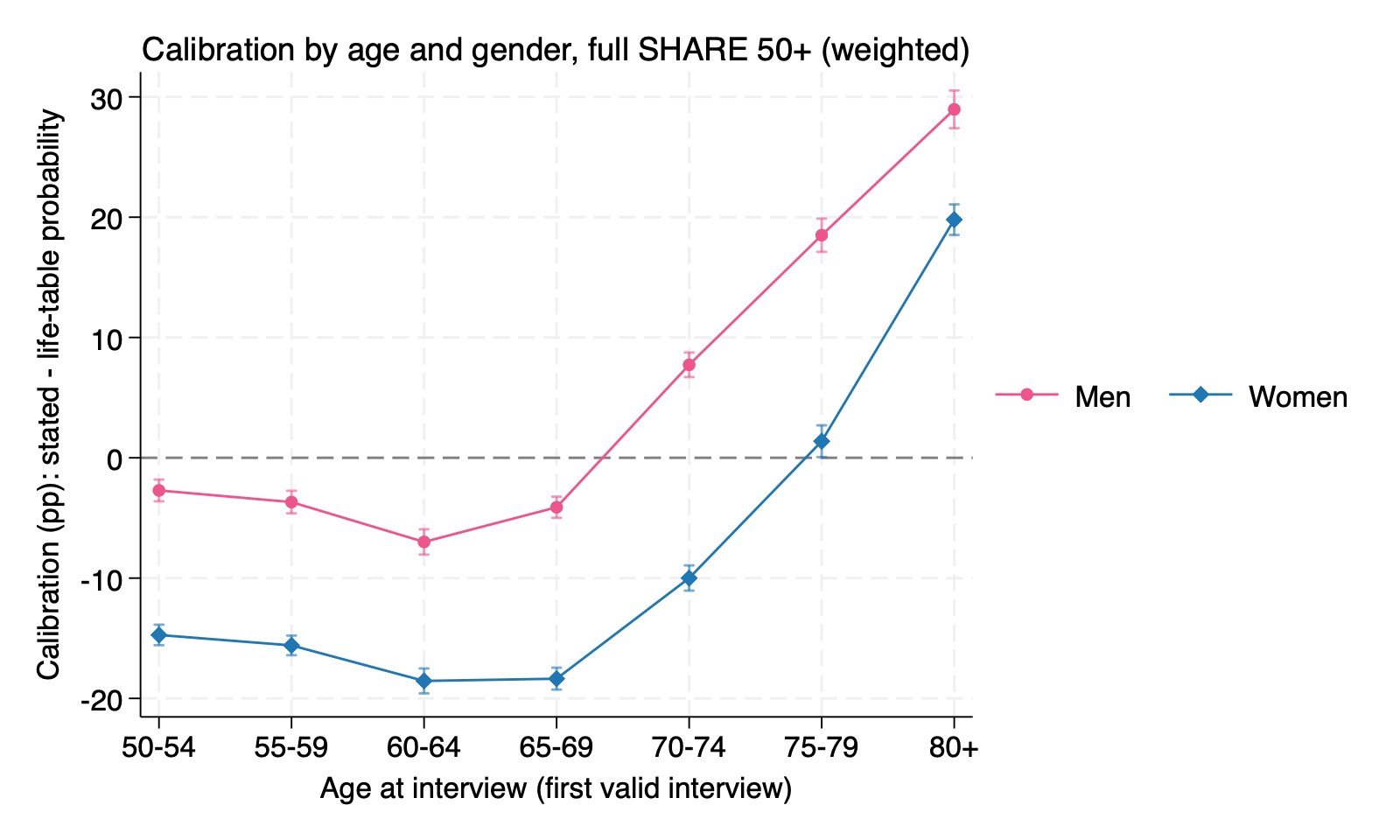}
\caption{Calibration gap by age band and gender, SHARE respondents aged 50 and older.}
\label{fig:calibage}
\par\medskip
\begin{minipage}{0.95\textwidth}
\footnotesize \emph{Notes:} Mean calibration gap (stated expectation minus the sex-by-country-by-year life-table probability of the same event, in percentage points) at each respondent's first interview with a valid expectation, weighted as in Table~\ref{tab:calib}, with 95\% confidence intervals. Positive values indicate optimism relative to the actuarial benchmark.
\end{minipage}
\end{figure}

Figure~\ref{fig:calibage} traces the gap across age bands. Both genders drift towards optimism with age, in roughly parallel fashion, but from different starting points: men cross into net optimism around 70 and reach $+18$ percentage points by 75--79; women improve from $-19$ at 60--64 to $-10$ by 70--74 and cross into net optimism only after 75. The implication is that, while the revision in the Results section happens between two groups, they start at markedly different distances from their actuarial benchmarks. Before the event, men's expectations are close to their actuarial benchmark, whereas women's are 10 points below theirs in the population and 16 points below in the ever-treated sample.

\begin{figure}[htbp]
\centering
\includegraphics[width=0.85\textwidth]{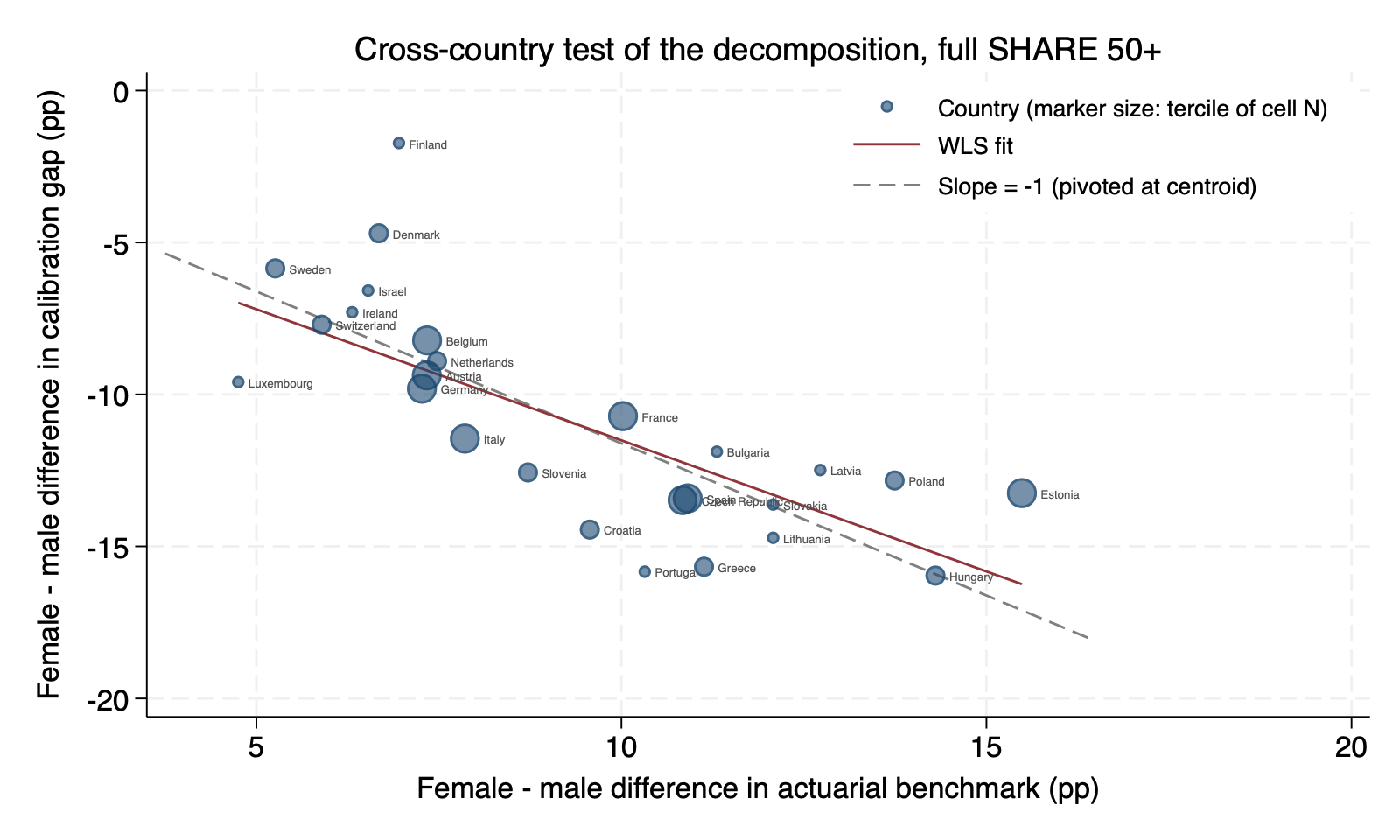}
\caption{Cross-country test of the decomposition: gender differences in calibration gaps against gender differences in actuarial benchmarks.}
\label{fig:xcountry}
\par\medskip
\begin{minipage}{0.95\textwidth}
\footnotesize \emph{Notes:} Each point is a country (26 countries, SHARE respondents aged 50 or older at their first interview with a valid expectation, cell means weighted as in Table~\ref{tab:calib}); marker size indicates the tercile of cell size (smallest to largest). The dashed line has slope $-1$ (the value implied if stated beliefs incorporate none of the survival advantage), drawn through the weighted sample centroid so that it shares a pivot with the fit and the comparison isolates the slope; the solid line is the weighted least squares fit (slope $-0.86$, SE 0.18; weighted $R^2 = 0.57$; harmonic-mean cell weights, robust standard errors). Using the gender difference in HMD survival from 60 to 80 (2015 period tables) as an external benchmark measure gives a slope of $-0.51$ (SE 0.10). Under the WPP cohort benchmark described below the slope is $-0.92$ (SE 0.19).
\end{minipage}
\end{figure}

If stated beliefs do not incorporate the actuarial advantage of women, the gender difference in calibration gaps must vary across countries one-for-one with the gender difference in benchmarks, which is largest where men die youngest, while the gender difference in stated beliefs stays flat. Figure~\ref{fig:xcountry} reports the test for the twenty-six countries. The female--male difference in calibration gaps tracks the female--male difference in benchmarks with a slope of $-0.86$ (SE 0.18). Women's mean gap is negative in 25 of the 26 countries and men's is positive in 19. Women in Hungary, Estonia, Poland and the other Central and Eastern European countries are among the most pessimistic in Europe by our measure not because they state lower chances than men in the same countries, but because the mortality of those men sets the actuarial benchmark twelve to sixteen points apart. The ever-treated sample gives a slope of $-0.95$ (SE 0.24) across the twenty countries with at least fifteen respondents per gender cell. Within gender, by contrast, stated chances track national mortality closely: across the same twenty-six countries, a regression of the mean stated chance on the mean benchmark, with the same weights, has a slope of 0.80 (SE 0.11) for men and 0.84 (SE 0.21) for women. Respondents are informed about the level of mortality in their own country; what their stated chances do not carry is the female advantage within it.

Mean reversion towards the centre of the scale would also produce gender-flat stated beliefs, but response styles are gender-symmetric in our data (Appendix~\ref{app:heaping}) and the stated numbers predict actual mortality (\secref{sec:valid}), so the gap does not seem to reflect an artefact of how women use the scale. Part of the shortfall may carry information rather than error: subjective expectations in the 1992 HRS anticipated the direction of subsequent revisions to official female life tables \citep{Perozek2008}, which is one reason we speak of a calibration gap rather than a mistake. The elicitation frame also moves levels: asking the chance of living to a target age raises stated survival relative to asking the chance of dying by it, by more than age or health move it \citep{Payne2013}. Because all respondents answer under the same living-to frame, this does not affect the comparison between men and women. It does affect how the levels are read: the living-to frame inflates stated survival, so men's near-zero average gap likely partly reflects this inflation rather than accuracy, and women's understatement would be even larger under the dying-by frame.

The period life table describes a synthetic cohort exposed to the mortality of a single year, and so understates the survival of real cohorts if mortality keeps falling. We therefore repeat the calibration against the cohort life tables of the United Nations World Population Prospects 2024, which follow each respondent's birth cohort along its own diagonal and use the UN's projected mortality for the years after 2023 \citep{WPP2024}. The WPP period tables reproduce the HMD gaps to within 0.1 of a point. The cohort benchmark raises the survival chances of both sexes, by more for men, and moves the mean gap to $-3.0$ for men and $-12.4$ for women ($-4.7$ and $-18.0$ in the ever-treated sample); the gender difference narrows from 11.0 to 9.4 points, and the cross-country slope is $-0.92$ (SE 0.19) (Appendix Table~\ref{tab:calib_benchmarks}). Whether men are described as calibrated therefore depends on the benchmark: against the period table their mean gap is within a point of zero, against the cohort table it is three points below. The gender difference in calibration gaps is, by contrast, invariant to the choice of benchmark. Freezing the benchmark at 2019 for interviews from 2020 onward matters little: against the realised life table of the interview year, which includes COVID-19 mortality, the gap moves by about two points for men and one for women, and the gender difference by less than one point (available from the authors upon request).

\section{Predictive Validity}\label{sec:valid}

We link each respondent to their mortality record from the SHARE cross-wave coverscreen and, where available, to the cause of death from the End-of-Life module. Deaths without an End-of-Life interview have no recorded cause and are treated as censored. Of the 4,796 respondents, 468 (9.8\%) die during the panel, 11.5\% of men and 7.8\% of women, and 134 die from a cardiovascular cause.

We estimate Cox proportional-hazards models for time to death, which account for censoring and for the unequal length of follow-up across respondents, with the pre-shock expectation (per 10 percentage points) as the predictor; logit models for death during the panel, which treat death as a binary outcome and ignore both, give the same gradients and are reported in the table note. The most stringent specification conditions on age at $t = -1$, education, income, pre-shock chronic conditions, and pre-shock limitations of daily living, so the expectation's coefficient measures the information in stated beliefs beyond observable health. Age enters here as a direct control in a cross-sectional model, where the calendar-date misalignment discussed in \secref{sec:ident} does not arise.

Table~\ref{tab:mortality} presents the result. A 10-percentage-point higher pre-shock expectation predicts a 7\% lower hazard of death from any cause (hazard ratio 0.93, 95\% CI [0.90, 0.96]) and a 12\% lower hazard of cardiovascular death (HR 0.88, CI [0.83, 0.93]), conditional on objective health. The gradient on all-cause death is the same for men and women (HR 0.92 in both), and the gradient on cardiovascular death is somewhat steeper for women (HR 0.85 vs 0.90). Similar gradients between survival expectations and all-cause mortality appear in Dutch data linked to administrative deaths \citep{KutluKalwij2017}, and in the HRS survival expectations carry private information beyond objective hazards \citep{Khwaja2007}.

\begin{table}[htbp]
\centering
\begin{threeparttable}
\caption{Pre-shock subjective survival expectation predicts subsequent mortality.}
\label{tab:mortality}
\begin{tabular}{llrrr}
\toprule
Outcome & Sample & HR per $+10$ pp & 95\% CI & $p$ \\
\midrule
\multicolumn{5}{l}{\emph{All-cause mortality}} \\
\quad Cox & Pooled & 0.93 & [0.90, 0.96] & $< 0.001$ \\
\quad Cox & Men  & 0.92 & [0.89, 0.96] & $< 0.001$ \\
\quad Cox & Women & 0.92 & [0.88, 0.97] & 0.003 \\
\multicolumn{5}{l}{\emph{Cardiovascular mortality}} \\
\quad Cox & Pooled & 0.88 & [0.83, 0.93] & $< 0.001$ \\
\quad Cox & Men  & 0.90 & [0.83, 0.97] & 0.005 \\
\quad Cox & Women & 0.85 & [0.77, 0.93] & $< 0.001$ \\
\bottomrule
\end{tabular}
\begin{tablenotes}[flushleft]
\footnotesize
\item \emph{Notes:} Cox proportional-hazards models for time from the pre-shock anchor interview to death, from the SHARE cross-wave coverscreen, or to the last interview (censored). The cardiovascular-cause specification restricts the event to the End-of-Life module's main cause-of-death item in categories \{2, 3, 4\} (heart attack, stroke, other cardiovascular); other causes and deaths without a recorded cause are treated as censored. The predictor is the most recent valid pre-shock expectation, per $+10$ pp. Controls: age at $t = -1$, education, income, pre-shock chronic-condition count, pre-shock ADL limitations. Sample: the analytical sample, i.e.\ ever-treated respondents with a valid pre-shock expectation (N = 4,749 pooled, 2,528 men, 2,221 women, after covariate-missingness drops). The HR is the proportional change in the hazard of death per 10 pp higher expectation. Logit models for death during the panel with the same controls give odds ratios of 0.92 (pooled), 0.91 (men) and 0.91 (women) for all-cause death and 0.87, 0.90 and 0.83 for cardiovascular death.
\end{tablenotes}
\end{threeparttable}
\end{table}

Kaplan--Meier survival curves by tertile of pre-shock expectation (available from the authors upon request) separate the most pessimistic tertile from the other two within 7--10 years of the anchor, in both genders. Stated survival expectations therefore rank mortality risk correctly even where they are miscalibrated in level. Women's beliefs are sixteen points below their benchmark, yet still sort their actual survival prospects. The panel shows that for women, conditional on age and observed health, the stated numbers still seem to sort who dies.

\section{Results: Causal Effect of a CVD Shock}\label{sec:results}

In this section we report the dynamic and aggregate ATTs on survival expectations in response to a CVD shock, and their robustness to the survey's moving target age.

\FloatBarrier
\subsection{Main Estimates}\label{sec:main}

\begin{figure}[htbp]
\centering
\begin{subfigure}{0.48\textwidth}
 \includegraphics[width=\linewidth]{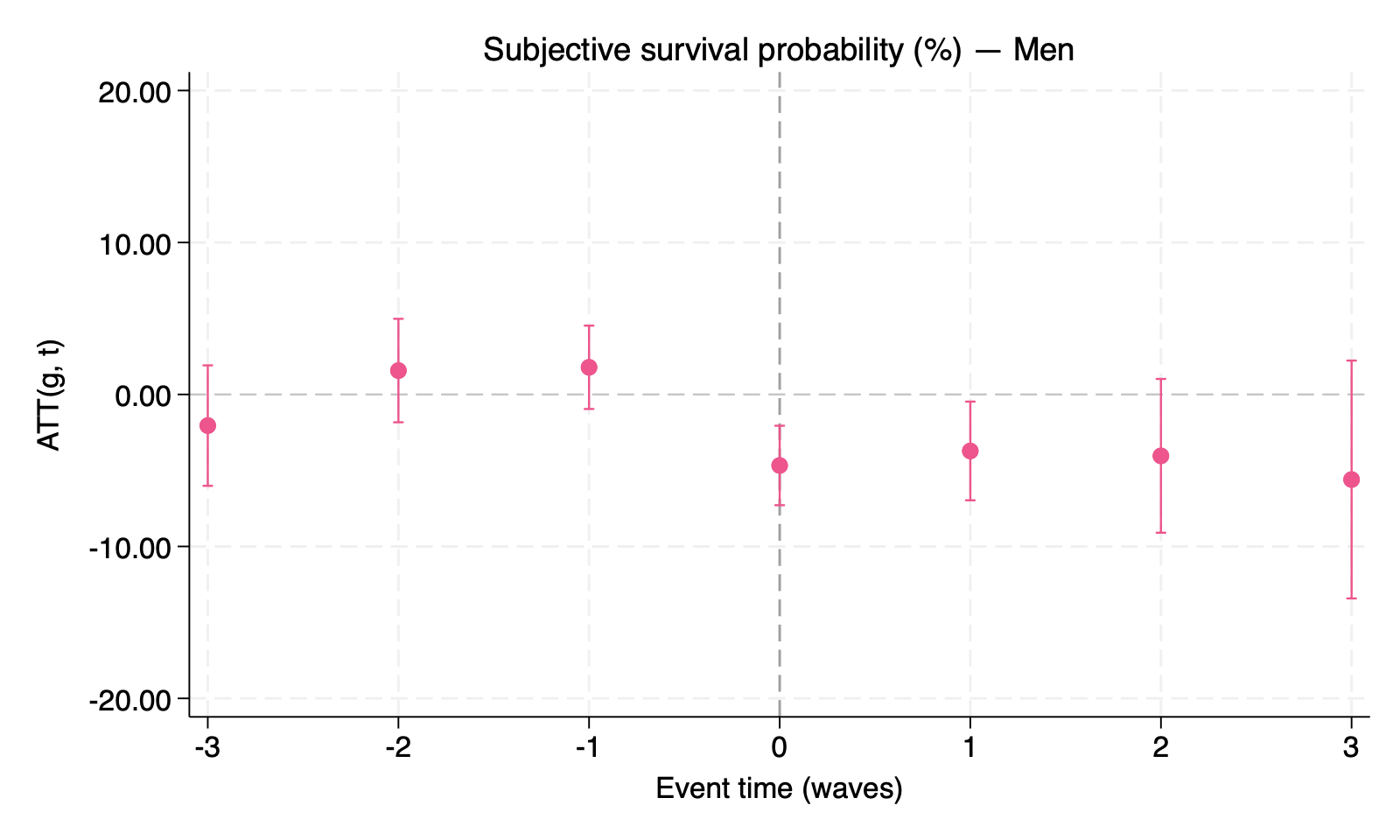}
 \caption{Men}
\end{subfigure}\hfill
\begin{subfigure}{0.48\textwidth}
 \includegraphics[width=\linewidth]{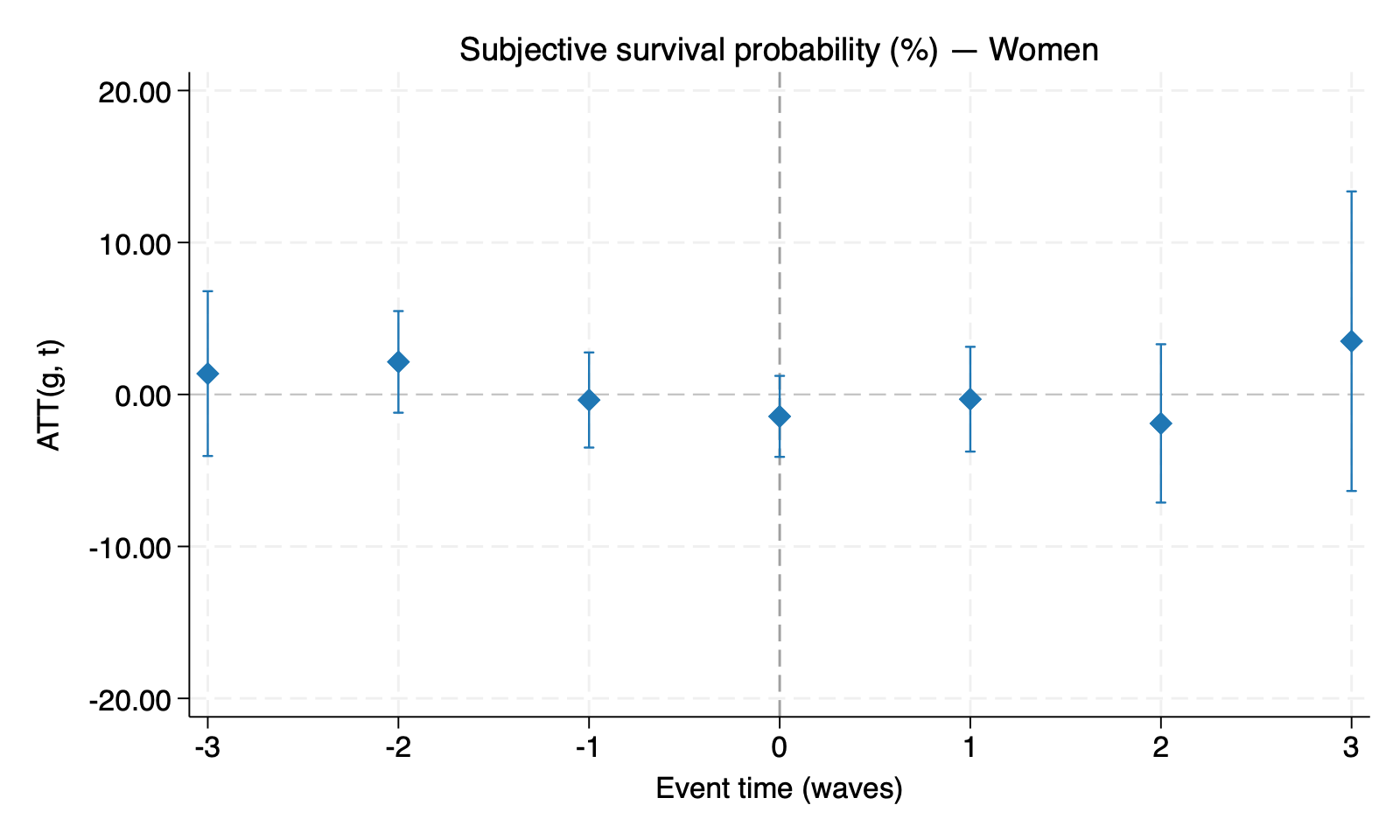}
 \caption{Women}
\end{subfigure}
\caption{Dynamic ATT estimates on the subjective survival expectation, by event time and gender.}
\label{fig:headline}
\par\medskip
\begin{minipage}{0.95\textwidth}
\footnotesize \emph{Notes:} \citet{CallawaySantAnna2021} doubly robust estimator with not-yet-treated controls. Vertical bars denote analytic 95\% confidence intervals, clustered at the individual level. Flat pre-period estimates are consistent with no anticipation and random treatment timing, and with parallel trends should timing not be random. Event times $-3$ to $+3$ are displayed; the aggregate ATTs in Table~\ref{tab:att} average over all post-shock periods.
\end{minipage}
\end{figure}

Figure~\ref{fig:headline} reports the dynamic ATTs by gender. Both genders show flat pre-trends, which supports parallel trends should treatment timing not be random (\secref{sec:ident}). For men, a fall begins at the shock wave and persists over the three post-shock waves (six to twelve calendar years), with no recovery ($-4.7$ at the shock wave and $-3.7$, $-4.0$ and $-5.6$ at the three following waves); for women, the post-shock estimates are close to zero at every event time. Table~\ref{tab:att} shows aggregate ATT over the time horizon. A first cardiovascular event lowers the stated expectation by 5.09 percentage points for men (SE 1.88) and by 0.62 for women (SE 1.96). To put this in perspective, the revision for men is about 8\% of the pre-shock mean and about one-fifth of a standard deviation, and it is within the range the literature reports for major diagnoses in the HRS \citep{HurdMcGarry2002, SmithTaylorSloan2001}. Amongst employed respondents in SHARE and ELSA, a matching design on a pooled acute shock (first heart attack, stroke, or cancer) yields revisions of $-8.0$ for men and $-8.6$ for women at the following wave \citep{TrevisanZantomio2016}, from a different population, design, and shock mix: employed respondents aged about 58 on average, matched within a single pair of waves, with two-thirds of the treated women having cancer.

\begin{table}[htbp]
\centering
\begin{threeparttable}
\caption{Aggregate ATT on subjective survival expectation, by gender.}
\label{tab:att}
\begin{tabular}{lrrrrr}
\toprule
Gender & ATT & SE & 95\% CI & $p$-value & N \\
\midrule
Men  & $-5.09$ & 1.88 & $[-8.78,\ -1.40]$ & 0.007 & 6,221 \\
Women & $-0.62$ & 1.96 & $[-4.45,\ 3.21]$ & 0.75 & 5,697 \\
\bottomrule
\end{tabular}
\begin{tablenotes}[flushleft]
\footnotesize
\item \emph{Notes:} \citet{CallawaySantAnna2021} doubly robust estimator with not-yet-treated controls; analytic standard errors based on the estimator's influence function, clustered at the individual level. Covariates: year of birth, education, and the inverse hyperbolic sine of household income, the latter two measured pre-shock. The aggregate averages the cohort-period effects over all post-shock periods, weighting each cohort by its size and number of post-shock periods. N is the estimation sample after covariate-missingness drops. Gender-gap test (independent samples $z$): difference $-4.47$ (men minus women), SE 2.71, $p = 0.10$.
\end{tablenotes}
\end{threeparttable}
\end{table}

The gender difference is 4.5 percentage points with a standard error of 2.7 ($p = 0.10$). A gap would need to be about 7.5 percentage points for the design to detect it with 80\% power, so a gap of 4.5 points cannot be distinguished from zero at conventional levels in the main specification; it is significant when the covariate vector includes pre-shock health or country indicators, at between 5.6 and 8.2 points (Appendix~\ref{app:method}). The male revision is large, persistent, and insensitive to the covariate vector; the female revision is small, moves within three points of zero across the covariate vectors we tested (Appendix~\ref{app:method}), and is not distinguishable from zero. Since men's expectations were close to their life-table benchmark before the event and women's were sixteen points below theirs, the revision takes men's expectations about five points below their pre-event benchmark, while women's stay where they were.

These aggregate estimates pool seven treatment cohorts, one for each wave in which a first cardiovascular event is recorded. Table~\ref{tab:groupatt} in Appendix~\ref{app:addtables} reports the effect separately by cohort, alongside the number of treated individuals behind each. There is no wave-3 cohort: the 2008--09 SHARELIFE wave collected retrospective life histories rather than the regular questionnaire, so it is absent from the panel. There is no wave-1 cohort either, because respondents already reporting cardiovascular disease at their first interview are excluded as prevalent cases: the design requires every respondent to be untreated when first observed. Every estimable cohort shows a negative revision for men, and so does the estimate at the shock wave itself in each of the five cohorts for which that cell is estimable ($-6.9$, $-5.7$, $-2.5$, $-3.4$ and $-9.1$ for the wave-2, 5, 6, 7 and 8 cohorts; the wave-4 cohort has no shock-wave cell because the expectation was not asked of re-interviewed respondents in that wave), each against a different pool of not-yet-treated controls. The wave-9 cohort has no post-shock interview, so its effect is not identified and those respondents enter the estimation only as not-yet-treated controls.

Attrition after the shock is substantial and differs by gender: of the respondents interviewed in the wave of the first CVD report, 13.3\% of men and 7.6\% of women are known to have died by event time $+3$, and 46\% and 44\% are alive but not interviewed or without a valid expectation. If the respondents who die soon after the event are also those who revised most, the estimates at later event times understate the revision. Restricting the estimation to respondents observed at $+1$ gives $-7.41$ for men (SE 2.31) and $+0.38$ for women (SE 2.51); the subsamples observed at $+2$ and $+3$ contain fewer than 700 respondents per gender and their estimates are imprecise (Appendix Table~\ref{tab:attrition_csdid}). Within the respondents observed at both event time 0 and $+3$, the mean expectation falls from 63.8 to 58.6 for men and from 63.4 to 55.9 for women, so the persistence of the decline is not a composition effect of who remains in the panel.

Two further splits point the same way. Relaxing the risk-score cut-off from two to three nearly doubles the sample but admits respondents with hypertension, diabetes, or an age above 65 before the event, for whom a cardiovascular event is less of a surprise; the ATT moves to $-1.79$ for men (SE 1.16) and $-1.49$ for women (SE 1.09), consistent with the belief response being concentrated among respondents for whom the event was unexpected. Splitting by shock type, heart attacks, four-fifths of events, reproduce the main result (event-study post-shock average $-4.12$ for men, SE 1.92, and $-0.06$ for women, SE 2.44), while the stroke estimates ($-3.59$, SE 5.98, and $+4.25$, SE 6.80, on about 1,100 person-waves per gender) are too imprecise to distinguish from zero or from the heart-attack estimates.

\FloatBarrier
\subsection{The Moving Target Age}\label{sec:target}

The survey's target age steps up as respondents age, so within-person changes in the expectation mix belief updating with a mechanical response to the moving horizon. The under-response of stated beliefs to the elicitation horizon is well documented \citep{Wu2015, Grevenbrock2021}; what a panel adds is that the horizon moves within person, deterministically with age. At event time $-3$, 7\% of respondents face a target age above the one at their first interview, against 79\% at $+3$.

Table~\ref{tab:targetage} first checks that the horizon is balanced between treated and control respondents under the main specification, which conditions on year of birth (\secref{sec:ident}). Over the post-shock window the treated cross 0.09 (men) and 0.11 (women) fewer target-age bands than their controls. At the shock wave itself, and at every event time before it, the difference is within 0.1 of a band. A one-band step in the target age lowers the stated probability of a respondent with no cardiovascular history by about nine points (the within-person estimate on SHARE respondents outside our sample is $-9.4$ for men and $-9.1$ for women), more than a first heart attack or stroke lowers it for men, so an imbalance of this size moves the aggregate estimates by less than one point, towards zero.

The remaining rows of Table~\ref{tab:targetage} apply alternative corrections for the moving target. A band-residualised outcome, purged of gender-by-target-age level differences, gives $-5.12$ for men (SE 1.98) and $+0.47$ for women (SE 1.99), with flat pre-trends; estimating the band means on SHARE respondents outside our sample who never report a cardiovascular event, so that they cannot absorb any of the treatment effect, gives $-5.54$ and $-0.33$. Adjusting the outcome by the within-person band-step effect gives $-6.85$ and $-1.84$. The heterogeneity-robust estimator of \citet{deChaisemartin2024}, which accepts the target-age band as a time-varying control, moves from $-5.76$ to $-7.20$ for men and from $-3.29$ to $-3.65$ for women when the band is added. Restricting the sample to observations at a constant target age, dropping each respondent the moment their elicitation horizon first shifts upward, retains about two-thirds of the person-waves and 3,824 respondents with both a pre- and a post-shock observation, and gives $-2.79$ for men (SE 1.69, $p = 0.10$) and $-1.77$ for women (SE 1.99, $p = 0.37$); this check discards the later post-shock waves in particular, where the men's revision is largest. The corrections agree: the men's revision remains between five and seven points, and the women's is statistically indistinguishable from zero in every specification that uses the estimator of Table~\ref{tab:att}. The dCDH rows are the exception: that estimator conditions on no covariates and constructs its control group differently, and it puts the women's revision at $-3.3$ and $-3.7$ with smaller standard errors. Both values lie inside the confidence interval of the main estimate, $[-4.45,\ 3.21]$, so the two estimators do not conflict.

\begin{table}[htbp]
\centering
\begin{threeparttable}
\caption{Effect of a first CVD event on the subjective survival expectation under alternative corrections for the moving target age, by gender.}
\label{tab:targetage}
\footnotesize
\begin{tabular}{lrrrr}
\toprule
 & \multicolumn{2}{c}{Men} & \multicolumn{2}{c}{Women} \\
\cmidrule(lr){2-3} \cmidrule(lr){4-5}
Specification & ATT & SE & ATT & SE \\
\midrule
Main specification (Table~\ref{tab:att}) & $-5.09$ & 1.88 & $-0.62$ & 1.96 \\
\quad bands crossed, treated minus controls & $-0.09$ & 0.02 & $-0.11$ & 0.03 \\
\addlinespace
\multicolumn{5}{l}{\emph{Corrections}} \\
\quad Band-residualised outcome, full sample & $-5.12$ & 1.98 & $0.47$ & 1.99 \\
\quad Band-residualised outcome, external first stage & $-5.54$ & 1.98 & $-0.33$ & 1.99 \\
\quad Within-person crossing-adjusted outcome & $-6.85$ & 1.97 & $-1.84$ & 2.00 \\
\quad dCDH one-step, no band control & $-5.76$ & 1.25 & $-3.29$ & 1.28 \\
\quad dCDH one-step, band as time-varying control & $-7.20$ & 1.43 & $-3.65$ & 1.36 \\
\quad Constant-horizon subsample & $-2.79$ & 1.69 & $-1.77$ & 1.99 \\
\bottomrule
\end{tabular}
\begin{tablenotes}[flushleft]
\footnotesize
\item \emph{Notes:} Aggregate post-shock ATTs on the stated survival expectation, in percentage points. All rows except the dCDH rows use the \citet{CallawaySantAnna2021} estimator of Table~\ref{tab:att}, with analytic standard errors clustered at the individual level; N $=$ 6,221 person-waves for men and 5,697 for women in the main-specification row, 5,559 and 5,074 in the residualised and crossing-adjusted rows, and 4,270 and 3,784 in the constant-horizon rows. Bands crossed: the same estimator applied to the number of target-age bands the respondent has crossed since the first interview, so the entry is the excess number of bands crossed by the treated relative to their controls over the post-shock window. The two residualised rows subtract gender-by-target-age-band means, estimated on all our person-waves and on SHARE respondents aged 50 or older who never enter our sample and report no heart attack or stroke, respectively. The crossing-adjusted row subtracts $\kappa$ times the number of bands the respondent's own target has moved, where $\kappa$ is the change in a respondent's own stated probability when the target moves up one band, estimated with person and wave fixed effects on the same external respondents ($-9.4$ for men, $-9.1$ for women). The dCDH rows use the estimator of \citet{deChaisemartin2024}, whose level is not directly comparable with the other rows; the comparison of interest is between the two dCDH rows. The constant-horizon row drops each respondent's waves from the first change in target age onward.
\end{tablenotes}
\end{threeparttable}
\end{table}

\section{A Comparison Shock: Cancer}\label{sec:cancer}

To examine whether the gender difference of the Results section is a general property of how men and women respond to bad news about mortality, or a property of the cardiovascular shock, we repeat the analysis with a first cancer diagnosis as the treatment. The sample includes respondents who are ever-treated, aged 50 or older, cancer-free at baseline, and observed before and after the cancer diagnosis; it contains 6,442 respondents (3,334 men, 3,108 women). The cardiovascular risk screen has no cancer analogue and is omitted.

\begin{figure}[htbp]
\centering
\begin{subfigure}{0.48\textwidth}
 \includegraphics[width=\linewidth]{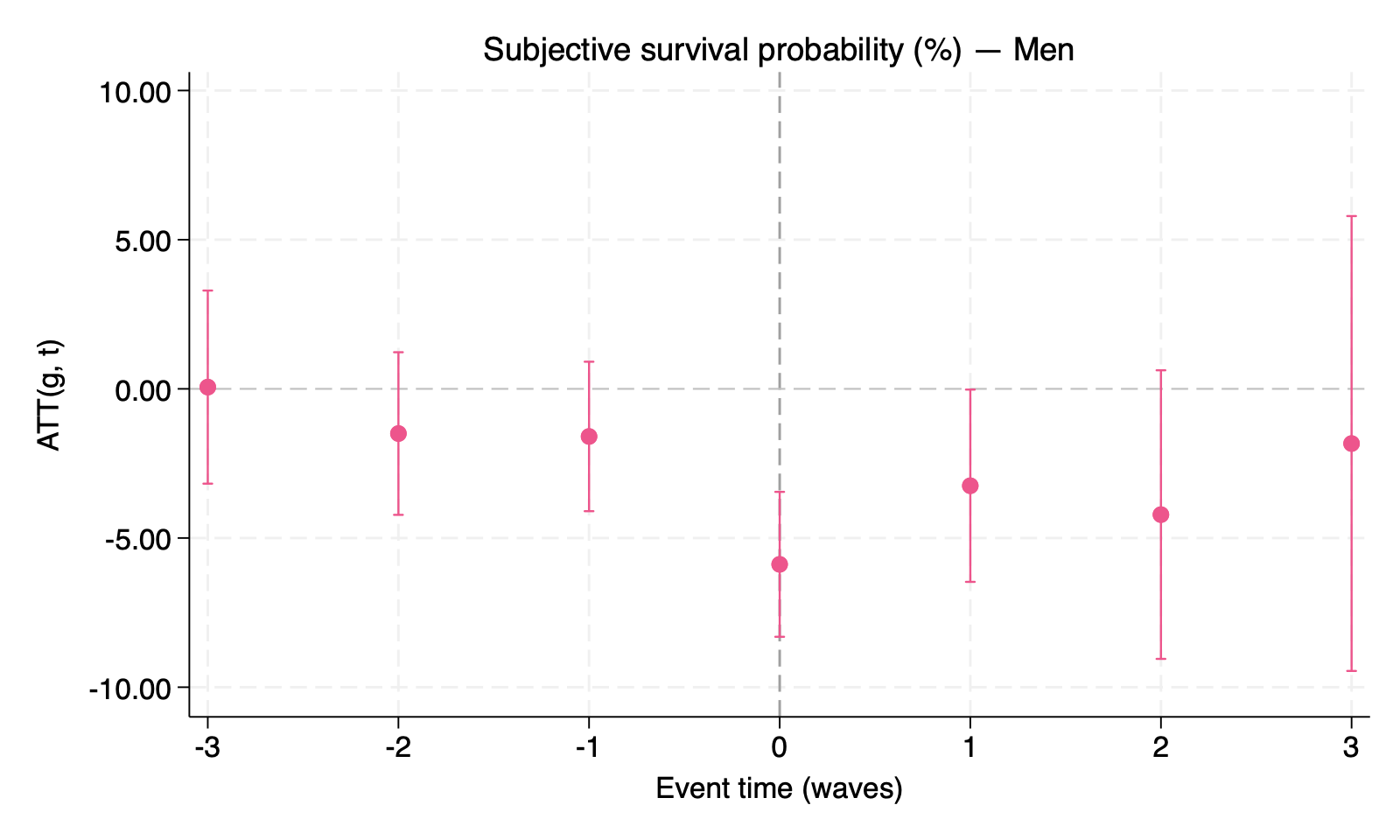}
 \caption{Men}
\end{subfigure}\hfill
\begin{subfigure}{0.48\textwidth}
 \includegraphics[width=\linewidth]{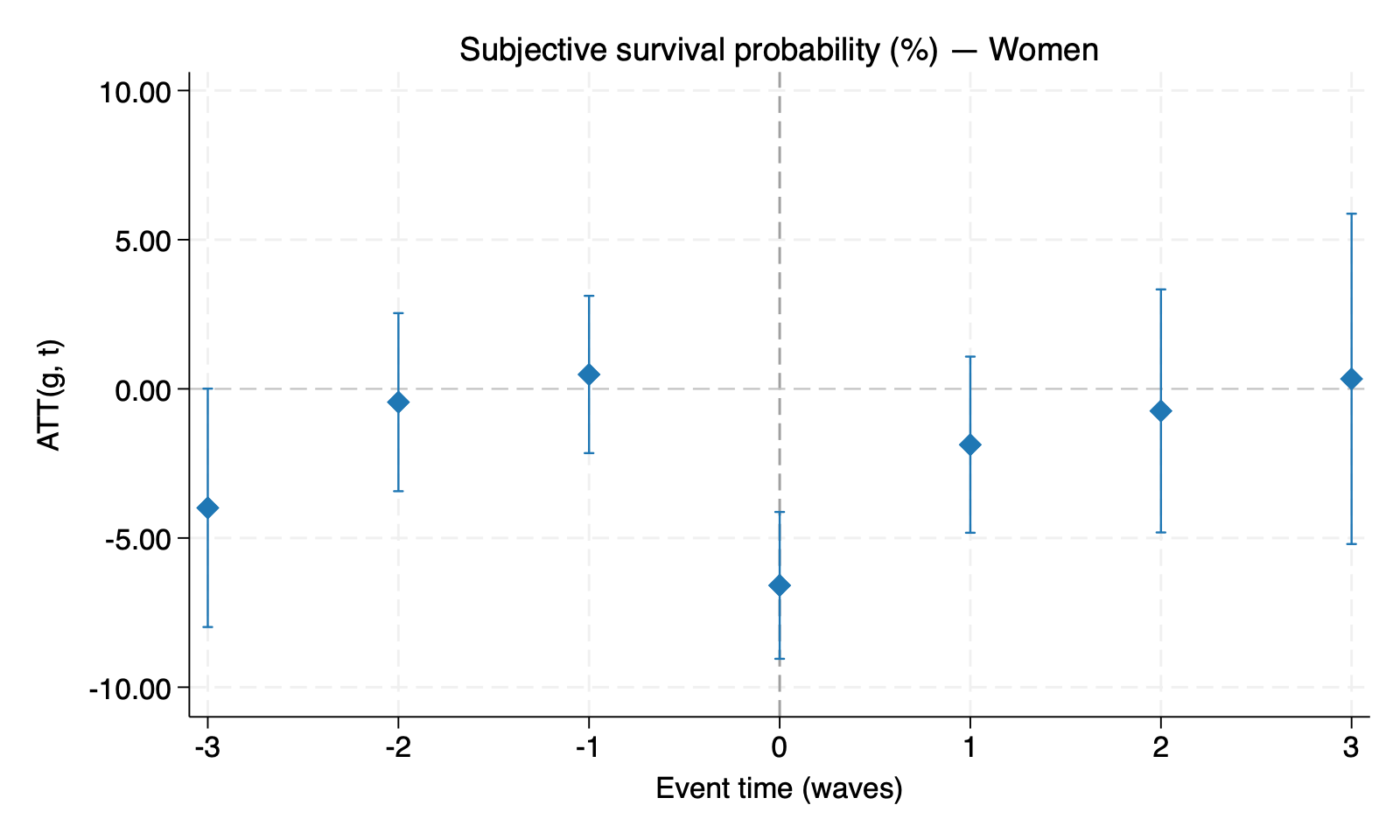}
 \caption{Women}
\end{subfigure}
\caption{Event study: ATT on the expectation following a first cancer diagnosis, by gender.}
\label{fig:cancer}
\par\medskip
\begin{minipage}{0.95\textwidth}
\footnotesize \emph{Notes:} Treatment: first wave reporting cancer. Sample: 6,442 ever-treated cancer respondents (3,334 men, 3,108 women). Estimation otherwise identical to Figure~\ref{fig:headline}. Aggregate ATTs: men $-4.29$ (SE 1.35, N $=$ 8,028 person-waves), women $-3.28$ (SE 1.29, N $=$ 7,592); gender-gap test $-1.01$ (SE 1.87, $p = 0.59$). The 446 respondents who appear in both the cardiovascular and the cancer samples do not drive either result: excluding them gives $-4.00$ and $-0.94$ for the cardiovascular shock and $-4.77$ and $-3.27$ for cancer.
\end{minipage}
\end{figure}

Figure~\ref{fig:cancer} presents the result. Men revise by 4.3 percentage points (SE 1.35, 95\% CI $[-6.9, -1.7]$) and women by 3.3 (SE 1.29, CI $[-5.8, -0.8]$); both are significant, and the gender difference of 1.0 points (SE 1.87, $p = 0.59$) is small. Women revise after a cancer diagnosis, where they do not after a cardiovascular event; the gender difference in the Results section is therefore a property of the cardiovascular shock rather than a general feature of how men and women respond to serious health news.

In designs that pool cardiovascular and cancer events \citep{TrevisanZantomio2016}, a gender comparison could in principle reflect the mix of health shocks in the treated sample rather than a stable updating rule; separating the shocks, we find that the updating rule is similar across genders for cancer and differs between them for the cardiovascular shock.

\section{Conclusion}\label{sec:concl}

Using eight waves of SHARE data from 28 countries, we estimate the causal effect of a first cardiovascular event on subjective survival expectations. Four findings emerge. First, women in SHARE underestimate their survival probability by 10 percentage points relative to sex-specific actuarial life tables, and by 16 points in the ever-treated sample, whereas men's expectations are, on average, within a few points of their life-table probability. This difference reflects disparities in the actuarial benchmark rather than in subjective beliefs themselves, and it survives benchmarking against cohort rather than period life tables. Second, the expectations predict mortality beyond observable health: a 7\% lower hazard of death per 10 points of expectation, 12\% for cardiovascular death. Third, a first cardiovascular event lowers men's expectation by about five percentage points, with no recovery within our window, and leaves women's unchanged. The survey's moving target age enters such estimates through the age covariate, and conditioning on birth year removes it. Fourth, the pattern does not generalise: a first cancer diagnosis produces smaller revisions of similar size for men and women.

A reporting-habits account of the calibration gap \citep{Comerford2021} cannot be fully separated from a belief account in our data: identical midrange compression applied to different actual probabilities predicts both the level fact and the cross-country slope. Three results nevertheless limit how much of the gap it can explain: the stated numbers predict mortality within each gender, conditional on observed health; response styles and focal-value use are near-identical across genders (Appendix~\ref{app:heaping}); and men's expectations are revised durably after a cardiovascular shock.

The difference between what moves the expectations and what does not seems informative. Men's stated chances fall by about five points after a first heart attack or stroke, personal news experienced directly. Women's show no fall we can detect after their own. The nine-point actuarial advantage that women hold over men is a population regularity no individual ever experiences, and it does not appear in the stated numbers. This pattern is consistent with expectation formation from experienced signals: women experience worse health than men day to day and never experience their own survival advantage, so expectations that track experienced health would reproduce the pattern we document \citep{DAcunto2021}. Our design does not identify this mechanism. The pattern is also consistent with the one population-based experiment that provided life-table survival information to older respondents \citep{Ciancio2024}: own-survival expectations did not respond to the information. Whether informing women of their survival advantage would close the calibration gap remains untested.

Subjective survival expectations are informative in ranking and responsive to health shocks in meaningful ways. In addition, we show that conditioning on year of birth, rather than on age at each respondent’s own event time, keeps the moving elicitation horizon out of the estimates, a solution that applies to any longitudinal survey that fields these questions with age-dependent targets. Finally, our data support a revision for men and none for women after a cardiovascular shock, and similar revisions for men and women after a cancer diagnosis.


\ifnum\anonymous=0
\medskip
\noindent\textbf{Acknowledgments.} This research was supported by the Independent Research Fund Denmark (grant 2033-00076B). AI-assisted tools (Claude, Anthropic) were used during the preparation of this manuscript to support drafting and editing, coding, \LaTeX{} typesetting, and checking citations against their sources. All use was under the authors' direction. The authors retain full responsibility for the analytical decisions, interpretations and final content of the manuscript.
\fi

\medskip
\noindent This paper uses data from SHARE Waves 1, 2, 4, 5, 6, 7, 8 and 9 (\citealp{BorschSupan2024}; see \citealp{BorschSupan2013} for methodological details) and from the Human Mortality Database \citep{HMD2026} and the United Nations World Population Prospects 2024 \citep{WPP2024}.

\IfFileExists{Demography/references.bib}{\bibliography{Demography/references}}{\bibliography{references}}  

\clearpage
\appendix
\setcounter{secnumdepth}{3}
\titleformat{\section}{\normalfont\bfseries\fontsize{14}{17}\selectfont}{\thesection}{1em}{}
\titleformat{\subsection}{\normalfont\bfseries\fontsize{12}{14}\selectfont}{\thesubsection}{1em}{}
\titleformat{\subsubsection}{\normalfont\itshape\fontsize{12}{14}\selectfont}{\thesubsubsection}{1em}{}
\renewcommand{\thesection}{A.\arabic{section}}
\setcounter{section}{0}
\renewcommand{\thetable}{A\arabic{table}}
\setcounter{table}{0}
\renewcommand{\thefigure}{A\arabic{figure}}
\setcounter{figure}{0}

\begin{center}{\fontsize{14}{17}\selectfont\bfseries Appendix}\end{center}

\section{Response Heaping at Focal Values}\label{app:heaping}

Probability questions elicit heaped responses at focal values, most prominently 0, 50, and 100, and at other multiples of ten. In this appendix we document the pattern by gender, to check that response styles do not differ between men and women in ways that would bias the gender comparisons.

\begin{figure}[htbp]
\centering
\begin{subfigure}{0.48\textwidth}
 \includegraphics[width=\linewidth]{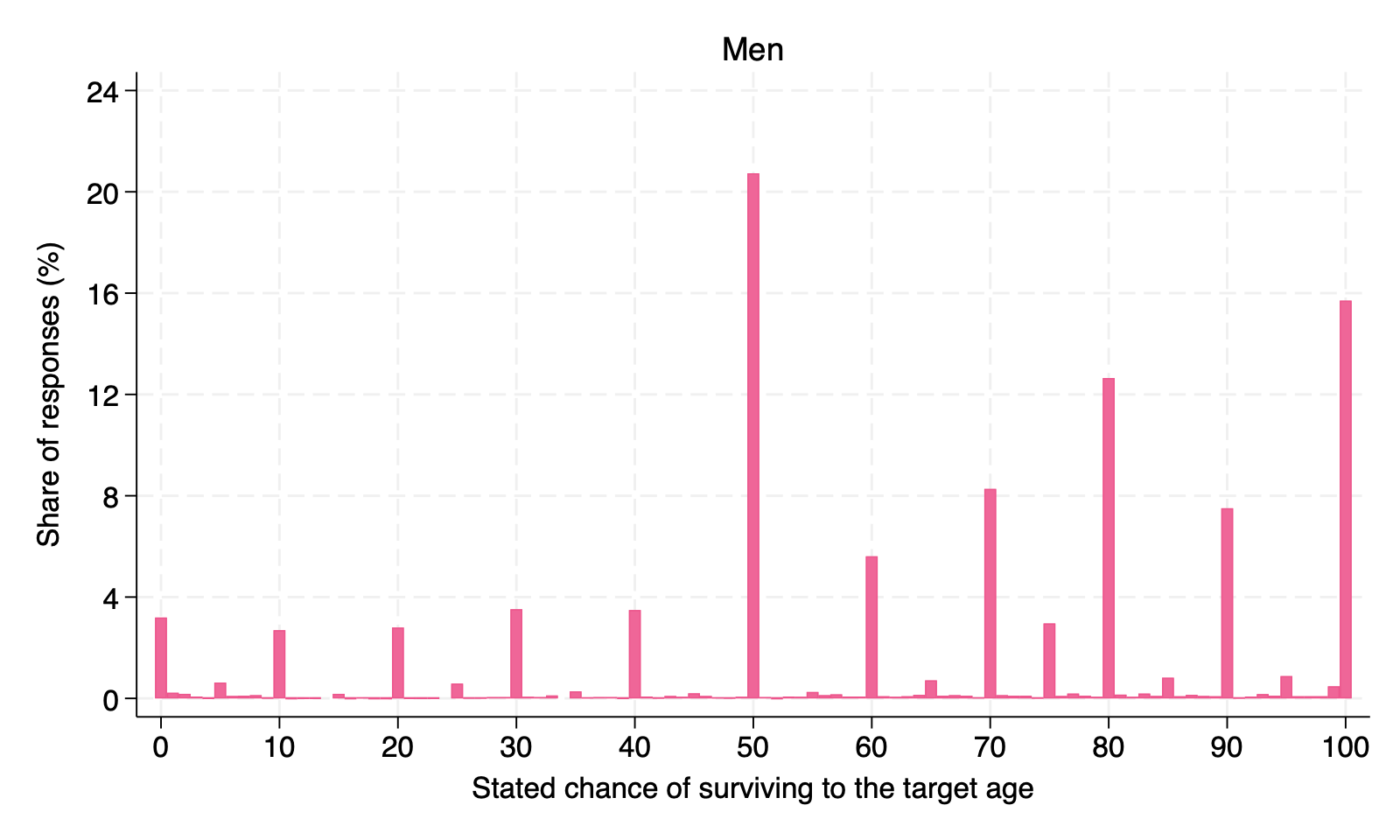}
 \caption{Men}
\end{subfigure}\hfill
\begin{subfigure}{0.48\textwidth}
 \includegraphics[width=\linewidth]{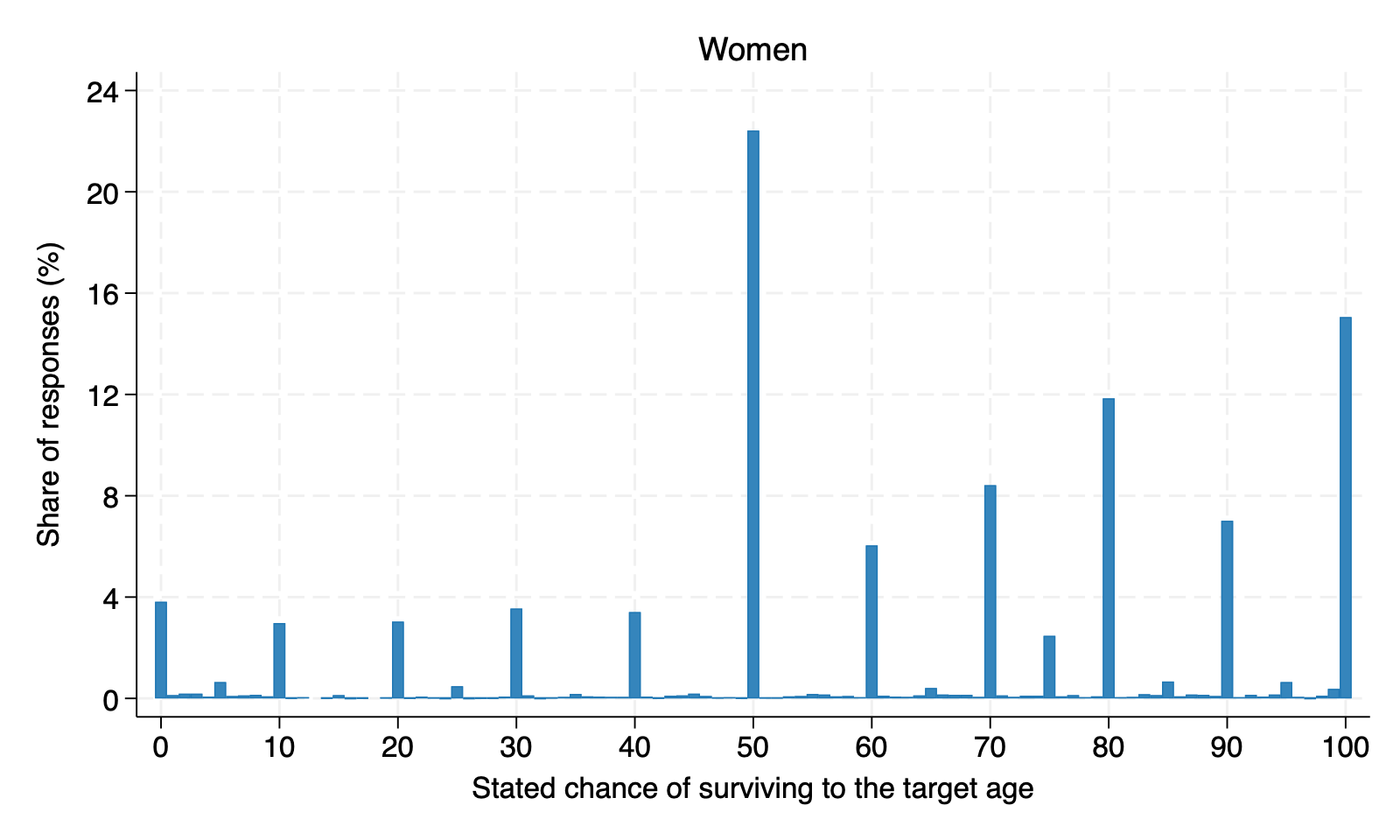}
 \caption{Women}
\end{subfigure}
\caption{Distribution of expectation responses at one-point resolution, by gender.}
\label{fig:heaping}
\par\medskip
\begin{minipage}{0.95\textwidth}
\footnotesize \emph{Notes:} Each bar is the share of person-wave responses at a given integer value. Multiples of 10 absorb 86\% of men's responses and 88\% of women's.
\end{minipage}
\end{figure}

Figure~\ref{fig:heaping} shows the two distributions. Multiples of ten account for 86\% of men's responses and 88\% of women's, with the same rank order of focal points in both genders: 50 first (21.0\% and 22.7\%), then 100, 80, 70, 90, and 60. The only visible asymmetry is small: women's responses are slightly heavier on 50 and 0, men's on 100 and 80, in line with the small gender difference in mean expectation. The distribution closely matches the corresponding HRS question, where 50 accounts for 22\% of responses and 100 for 15\% \citep{ManskiMolinari2010}, which suggests the pattern reflects how respondents answer probability questions rather than a feature of SHARE.

The difference-in-differences nets out any time-invariant rounding habit within respondent. The gender comparison runs within gender first, so level differences between men and women in response style drop out. The estimated revisions are also an order of magnitude larger than the gender asymmetry in focal-point use. Modelling the rounding explicitly barely changes substantive conclusions from these questions \citep{KleinjansVanSoest2014}. A focal 50 often expresses genuine uncertainty rather than a rounded probability \citep{KleinjansVanSoest2014, Manski2004}, and we interpret it as such in this paper.

\section{Additional Tables}\label{app:addtables}

Table~\ref{tab:baseline} reports baseline characteristics of the analytical sample by gender. Table~\ref{tab:groupatt} reports the cohort-specific ATTs behind the aggregate estimates of Table~\ref{tab:att}. Table~\ref{tab:attrition_csdid} re-estimates the main specification on the respondents observed after the shock (the Main Estimates subsection).

\begin{table}[htbp]
\centering
\begin{threeparttable}
\caption{Baseline characteristics by gender, measured at the latest pre-shock observation.}
\label{tab:baseline}
\begin{tabular}{lrr}
\toprule
 & Men (N = 2,557) & Women (N = 2,239) \\
\midrule
\multicolumn{3}{l}{\emph{Demographics}} \\
\quad Age at $t = -1$, mean (SD) & 62.98 (6.31) & 63.17 (6.36) \\
\quad Partnered (share) & 84.4\% & 72.0\% \\
\multicolumn{3}{l}{\emph{Survival expectations and labour force}} \\
\quad Subjective survival expectation (\%) & 66.57 (27.02) & 64.20 (27.49) \\
\quad Already retired (share) & 51.0\% & 50.1\% \\
\quad Currently smoking (share) & 31.6\% & 22.9\% \\
\multicolumn{3}{l}{\emph{Education (ISCED-97 bands)}} \\
\quad Lower secondary or less (0--2) & 32.1\% & 41.0\% \\
\quad Upper secondary (3--4) & 43.8\% & 39.9\% \\
\quad Tertiary (5--6) & 24.1\% & 19.1\% \\
\multicolumn{3}{l}{\emph{Household income (EUR, conditional on $> 0$)}} \\
\quad Median & 25,436 & 17,889 \\
\quad Mean & 39,152 & 29,464 \\
\multicolumn{3}{l}{\emph{Pre-shock health}} \\
\quad Chronic conditions, mean & 1.18 & 1.53 \\
\quad ADL limitations, mean & 0.14 & 0.18 \\
\quad IADL limitations, mean & 0.15 & 0.29 \\
\quad High doctor contact (share) & 56.1\% & 59.5\% \\
\bottomrule
\end{tabular}
\begin{tablenotes}[flushleft]
\footnotesize
\item \emph{Notes:} Age is measured at event time $-1$, constructed by rolling the age at the nearest pre-shock observation forward when $t = -1$ was not directly observed. All other characteristics are at the nearest pre-shock observation. Shares are within-gender, over non-missing observations. Household income excludes households reporting zero. High doctor contact = above the sample median number of doctor contacts at the shock wave. All 28 SHARE countries are represented; the five largest contributors are Belgium, Estonia, France, Czechia, and Germany.
\end{tablenotes}
\end{threeparttable}
\end{table}

\begin{table}[htbp]
\centering
\begin{threeparttable}
\caption{Cohort-specific ATT on the subjective survival expectation, by treatment wave and gender.}
\label{tab:groupatt}
\begin{tabular}{lrrrrrr}
\toprule
& \multicolumn{3}{c}{Men} & \multicolumn{3}{c}{Women} \\
\cmidrule(lr){2-4} \cmidrule(lr){5-7}
Treatment wave & ATT & SE & N & ATT & SE & N \\
\midrule
W2     & $-5.59$ & 3.90 & 176 & $-3.95$ & 4.65 & 176 \\
W4     & $-8.25$ & 5.09 & 196 & $-0.10$ & 4.28 & 187 \\
W5     & $-4.83$ & 2.51 & 283 & $-0.24$ & 2.57 & 255 \\
W6     & $-3.12$ & 2.50 & 350 & $0.76$ & 2.37 & 294 \\
W7     & $-3.38$ & 3.00 & 342 & $2.76$ & 2.61 & 275 \\
W8     & $-9.14$ & 4.61 & 194 & $-2.36$ & 3.88 & 172 \\
W9     & --    & --  & 258 & --    & --  & 229 \\
\bottomrule
\end{tabular}
\begin{tablenotes}[flushleft]
\footnotesize
\item \emph{Notes:} Cohort-specific ATT(g) from the \citet{CallawaySantAnna2021} estimator, averaged over each cohort's post-shock event times; specification as in Table~\ref{tab:att}. N is the number of distinct treated individuals first reporting a cardiovascular event in that wave. The wave-9 cohort has no post-shock wave, so its effect is not estimable; those respondents enter only as not-yet-treated controls, and their treated N is still reported.
\end{tablenotes}
\end{threeparttable}
\end{table}

\begin{table}[htbp]
\centering
\begin{threeparttable}
\caption{Aggregate ATT on the subjective survival expectation, restricted to respondents observed after the shock.}
\label{tab:attrition_csdid}
\begin{tabular}{llrrrrr}
\toprule
Sample & Gender & ATT & SE & 95\% CI & $p$-value & Respondents \\
\midrule
Main (Table~\ref{tab:att}) & Men  & $-5.09$ & 1.88 & $[-8.78,\ -1.40]$ & 0.007 & 1,799 \\
              & Women & $-0.62$ & 1.96 & $[-4.45,\ 3.21]$ & 0.75 & 1,588 \\
Observed at $+1$ & Men  & $-7.41$ & 2.31 & $[-11.93,\ -2.89]$ & 0.001 & 853 \\
         & Women & $0.38$ & 2.51 & $[-4.53,\ 5.30]$ & 0.88 & 761 \\
Observed at $+2$ & Men  & $-1.17$ & 4.00 & $[-9.01,\ 6.68]$ & 0.77 & 674 \\
         & Women & $1.94$ & 4.79 & $[-7.45,\ 11.32]$ & 0.69 & 634 \\
Observed at $+3$ & Men  & $-0.41$ & 3.26 & $[-6.79,\ 5.97]$ & 0.90 & 384 \\
         & Women & $-5.86$ & 4.61 & $[-14.90,\ 3.17]$ & 0.20 & 409 \\
\bottomrule
\end{tabular}
\begin{tablenotes}[flushleft]
\footnotesize
\item \emph{Notes:} Estimation identical to Table~\ref{tab:att}, on the treated respondents with a valid expectation at the stated event time and their not-yet-treated controls. Respondents is the number of distinct individuals in the pair-balanced estimation sample; all are ever-treated, and a respondent may serve as a not-yet-treated control before their own shock. Of the respondents interviewed in the wave of the first CVD report, in the cohorts for which event time $+3$ falls within the panel, 13.3\% of men and 7.6\% of women are recorded as deceased in the SHARE cross-wave coverscreen by that wave; deaths not reported to SHARE are not counted, so these shares are lower bounds. Within the respondents observed at both event time 0 and $+3$, the mean expectation is 63.8 at 0 and 58.6 at $+3$ for men, and 63.4 and 55.9 for women.
\end{tablenotes}
\end{threeparttable}
\end{table}

\section{Robustness: Alternative Covariate Vectors}\label{app:method}

This appendix reports the robustness of the main estimates to the covariate vector.

The main specification conditions on year of birth, education, and household income. Table~\ref{tab:specs} reports three richer alternatives: adding pre-shock health (chronic conditions, ADL, IADL, activity limitation), adding country indicators, and adding both. Pre-shock health moves the male estimate from $-5.1$ to $-6.0$ and leaves the female estimate near zero, and the gender difference becomes significant ($p = 0.02$). Country indicators lower the male estimate slightly, to $-4.5$, and move the female estimate above zero, to $+1.5$, with little change in precision, so the gender difference widens to 6.0 points. These shifts may partly reflect differences in country composition across cohorts: countries that entered SHARE later are observed only in the later cohorts, which limits the variation available to distinguish country effects from treatment effects. The gender difference is between 4.5 and 8.2 points under the four specifications.

\begin{table}[!htbp]\centering
 \begin{threeparttable}
 \caption{Gender gap in the ATT on the survival expectation: split-sample difference tests, by covariate specification.}
 \label{tab:specs}
 \begin{tabular}{lrrrrrr}
  \toprule
  Spec & ATT men & ATT women & Diff & SE(diff) & z & p \\
  \midrule
  A: main specification & -5.09 & -0.62 & -4.47 & 2.71 & -1.65 & 0.100 \\
  B: + health & -6.04 & -0.42 & -5.62 & 2.42 & -2.32 & 0.020 \\
  C: + country FE & -4.53 & 1.48 & -6.01 & 2.48 & -2.42 & 0.015 \\
  D: + health + country FE & -5.61 & 2.57 & -8.18 & 2.55 & -3.20 & 0.001 \\
  \bottomrule
 \end{tabular}
 \begin{tablenotes}[flushleft]\footnotesize
  \item \emph{Notes:} Estimation identical to Table~\ref{tab:att} except for the covariate vector. Pre-shock health = chronic-condition count, ADL and IADL limitations, and the global activity limitation indicator, at the pre-shock anchor. Country indicators enter as pre-treatment covariates in the propensity and outcome models, not as fixed effects. Specification A reproduces Table~\ref{tab:att} and is our main specification. The gender-gap $z$-test is marginal under specification A ($p = 0.10$) and significant under B--D ($p$ between 0.001 and 0.02).
 \end{tablenotes}
 \end{threeparttable}
\end{table}

\section{Calibration: Additional Tables}\label{app:revtables}

Table~\ref{tab:calib_full} reports the calibration gap of \secref{sec:calib} for the full SHARE sample, unweighted and weighted, at the first interview and pooled over all person-waves, and for the ever-treated analytical sample. Table~\ref{tab:calib_full_adjusted} reports the gender differences in stated expectations, benchmarks and calibration gaps with and without age-band and country indicators. Table~\ref{tab:calib_benchmarks} repeats the calibration against the period and cohort life tables of the United Nations World Population Prospects 2024.

\begin{table}[htbp]
\centering
\caption{Calibration of survival expectations against sex-specific HMD life tables: full SHARE 50+ sample and ever-treated analytical sample}
\label{tab:calib_full}
\footnotesize
\resizebox{\textwidth}{!}{%
\begin{tabular}{lrrrr}
\toprule
 & \multicolumn{3}{c}{Full SHARE 50+} & \multicolumn{1}{c}{Ever-treated CVD} \\
\cmidrule(lr){2-4}\cmidrule(lr){5-5}
 & First interview & First interview & All person-waves & Latest pre-shock \\
 & unweighted & weighted & weighted & unweighted \\
\midrule
\multicolumn{5}{l}{\emph{Men}} \\
N &  61,902 &  61,717 &  143,252 &   2,519 \\
Stated expectation, mean &  61.47 &  63.16 &  63.59 &  66.57 \\
Life-table benchmark, mean &  58.49 &  62.47 &  60.35 &  68.16 \\
Calibration gap, mean &   2.98 &   0.70 &   3.25 &  -1.59 \\
\quad median &   3.83 &   2.91 &   4.55 &   1.25 \\
\quad SD &  29.87 &  29.08 &  29.28 &  26.96 \\
Share optimistic (calib $>$ 0), \% &   55.2 &   53.9 &   56.5 &   52.2 \\
\midrule
\multicolumn{5}{l}{\emph{Women}} \\
N &  75,661 &  75,037 &  180,878 &   2,189 \\
Stated expectation, mean &  61.34 &  61.19 &  61.10 &  64.31 \\
Life-table benchmark, mean &  70.60 &  71.46 &  68.19 &  80.56 \\
Calibration gap, mean &  -9.27 &  -10.27 &  -7.09 &  -16.24 \\
\quad median &  -7.00 &  -7.74 &  -6.23 &  -13.68 \\
\quad SD &  29.77 &  29.68 &  30.07 &  27.35 \\
Share optimistic (calib $>$ 0), \% &   39.2 &   37.9 &   41.2 &   31.6 \\
\midrule
\multicolumn{5}{l}{\emph{Difference (women $-$ men)}} \\
Stated expectation, mean &  -0.14 &  -1.97 &  -2.50 &  -2.26 \\
Life-table benchmark, mean &  12.12 &   9.00 &   7.84 &  12.40 \\
Calibration gap, mean &  -12.25 &  -10.97 &  -10.33 &  -14.65 \\
\quad SE of difference in means & (0.16) & (0.31) & (0.27) & \\
\bottomrule
\end{tabular}}
\par\medskip
\begin{minipage}{\textwidth}
\footnotesize
\emph{Notes:} Calibration $=$ stated probability of reaching the SHARE target age minus the life-table probability of the same event (sex $\times$ country $\times$ year HMD period life table; benchmark year frozen at 2019 for interviews from 2020 onward; Israel 2016). Full sample: SHARE Waves 1, 2 and 4--9, respondents aged 50 or older with a valid stated expectation and a target age above current age; Cyprus, Malta and Romania are not in the HMD and are excluded. First interview: one row per respondent at the first interview with a valid calibration gap. All person-waves: N counts person-waves, SE of the difference clustered by respondent. Weighted columns use the SHARE calibrated cross-sectional individual weight of the row's own wave; rows without a weight are dropped from the weighted columns only. Ever-treated: the analytical sample of the Analytical Sample subsection at its latest pre-shock observation, 4,708 of the 4,796 respondents after excluding the 38 in Cyprus, Malta and Romania and 50 with a missing target age at that observation. Robust SEs unless stated.
\end{minipage}
\end{table}

\begin{table}[htbp]
\centering
\caption{Gender differences in stated expectations, life-table benchmarks and calibration gaps: raw and composition-adjusted}
\label{tab:calib_full_adjusted}
\begin{threeparttable}
\begin{tabular}{lrr}
\toprule
Outcome (coefficient on female) & Raw & + age band, country indicators \\
\midrule
Stated expectation &  -1.97 &  -0.11 \\
 & (0.43) & (0.50) \\
Life-table benchmark &   9.00 &  12.74 \\
 & (0.67) & (0.53) \\
Calibration gap &  -10.97 &  -12.86 \\
 & (0.49) & (0.48) \\
\midrule
N (respondents) &  136,754 &  136,754 \\
Countries (clusters) &  26 &  26 \\
\bottomrule
\end{tabular}
\begin{tablenotes}[flushleft]
\footnotesize
\item \emph{Notes:} Weighted least squares (SHARE calibrated cross-sectional individual weight) on the full SHARE 50+ sample at each respondent's first interview with a valid calibration gap. Standard errors clustered by country in parentheses. Age bands: 50--54, \ldots, 75--79, 80+. Because calibration $=$ stated $-$ benchmark, the calibration coefficient equals the stated minus the benchmark coefficient within each column.
\end{tablenotes}
\end{threeparttable}
\end{table}

\begin{table}[htbp]
\centering
\caption{Calibration of survival expectations under period and cohort life-table benchmarks}
\label{tab:calib_benchmarks}
\footnotesize
\begin{threeparttable}
\begin{tabular}{lrrr}
\toprule
 & Men & Women & Women $-$ Men \\
\midrule
\multicolumn{4}{l}{\emph{A. Full SHARE 50+ sample, first interview (weighted)}} \\
N (respondents) & 61,678 & 74,938 & \\
Stated expectation, mean & 63.18 & 61.27 & -1.91 \\
\emph{Benchmark, mean} & & & \\
\quad HMD period & 62.50 & 71.60 & 9.10 \\
\quad WPP period & 62.51 & 71.61 & 9.11 \\
\quad WPP cohort & 66.14 & 73.66 & 7.52 \\
\emph{Calibration gap, mean} & & & \\
\quad HMD period & 0.68 & -10.33 & -11.02 \\
\quad WPP period & 0.68 & -10.34 & -11.02 \\
\quad WPP cohort & -2.95 & -12.39 & -9.43 \\
\emph{Calibration gap, median} & & & \\
\quad HMD period & 2.91 & -7.79 & -10.71 \\
\quad WPP cohort & -0.64 & -9.64 & -9.00 \\
\midrule
\multicolumn{4}{l}{\emph{B. Ever-treated analytical sample, latest pre-shock observation (unweighted)}} \\
N (respondents) & 2,519 & 2,189 & \\
Stated expectation, mean & 66.57 & 64.31 & -2.26 \\
\emph{Benchmark, mean} & & & \\
\quad HMD period & 68.16 & 80.56 & 12.40 \\
\quad WPP period & 68.11 & 80.47 & 12.36 \\
\quad WPP cohort & 71.27 & 82.27 & 11.00 \\
\emph{Calibration gap, mean} & & & \\
\quad HMD period & -1.59 & -16.24 & -14.65 \\
\quad WPP period & -1.54 & -16.16 & -14.62 \\
\quad WPP cohort & -4.70 & -17.95 & -13.26 \\
\emph{Calibration gap, median} & & & \\
\quad HMD period & 1.25 & -13.68 & -14.93 \\
\quad WPP cohort & -1.64 & -15.15 & -13.51 \\
\bottomrule
\end{tabular}
\begin{tablenotes}[flushleft]
\footnotesize
\item \emph{Notes:} Calibration gap $=$ stated probability of reaching the SHARE target age minus the life-table probability of the same event. HMD period: sex $\times$ country $\times$ year Human Mortality Database table, year $=$ min(interview year, 2019) (Israel: 2016). WPP period: United Nations World Population Prospects 2024 period table, same rule. WPP cohort: survival along the respondent's own birth-cohort diagonal, using each future calendar year's UN medium-variant mortality (2024 onward are projections), so it incorporates the UN's assumed mortality improvements. WPP closes its tables at age 100, so respondents whose target age exceeds 100 are excluded from this comparison. Cyprus, Malta and Romania are excluded as in Table~\ref{tab:calib}. Panel A weights with the SHARE calibrated cross-sectional individual weight. The cross-country slope of Figure~\ref{fig:xcountry} under the WPP cohort benchmark is $-0.92$ (SE 0.19) for the calibration gap and $0.08$ (SE 0.19) for stated beliefs.
\end{tablenotes}
\end{threeparttable}
\end{table}

\section{Danish Registry Validation}\label{app:danish}

The main analysis uses self-reported health conditions in SHARE to study the effects of adverse health shocks across a broad set of European countries. A potential concern with this approach is that survey respondents may report diagnoses imperfectly. Health conditions may be underreported because respondents are unaware of, forget, or choose not to disclose a diagnosis, while differences in interpretation or reporting behavior may also generate false positive reports. Such measurement error could affect both the composition of the treatment group and the estimated response to a health shock.

To assess the importance of this concern, we conduct a complementary analysis for Denmark, where SHARE respondents can be linked to administrative hospital records using unique personal identifiers. The Danish registers provide diagnosis and admission dates independently of respondents’ survey answers, allowing us to identify health shocks from administrative records rather than self-reports. We use the linked data for two purposes. First, we compare registry-recorded diagnoses with the corresponding conditions reported in SHARE to quantify the extent of under- and overreporting. Second, we re-estimate the effects of health shocks using registry-defined diagnoses and treatment dates. While SHARE data linkages are available for Germany, Netherlands, Finland, and Denmark, this analysis is limited to Denmark due to data access requirements. It nevertheless provides a validation of the SHARE-based treatment measures and a robustness check on the main cross-country results.

The linked Danish sample is considerably smaller than the sample used in the main analysis. This reflects several sources of sample loss. Most importantly, some Danish SHARE respondents lack the personal identifier required for linkage to the administrative registers. The resulting estimates should therefore be interpreted primarily as a validation exercise rather than as a separately powered analysis of the Danish population.

\subsection{Data and Descriptives}

\subsubsection{Data and Sample Construction}

We link Danish respondents in the Survey of Health, Ageing and Retirement in Europe (SHARE) to population-wide Danish administrative registers using unique personal identifiers. The SHARE data link to the Danish registry cover waves 1, 2, 4, 5, and 6, conducted in 2004, 2007, 2011, 2013, and 2015. We exclude respondents who cannot be linked to the registers. SHARE provides information on subjective survival expectations and self-reported health. The administrative registers provide hospital admission and diagnosis records, as well as information on age, sex, household composition, municipality, education, and income.

We organize the linked data as an individual-by-SHARE-wave panel. 
We consider three types of acute health shocks. Cancer shocks are hospital admissions with an ICD-10 diagnosis beginning with C. Cardiovascular shocks are admissions for acute myocardial infarction, cardiac arrest, or stroke, corresponding to diagnosis codes I21, I46, and I60–I64. Due to small number of individuals who are treated in this sample, we also include injury shocks - diagnoses in the S category and selected T-category diagnoses (T07, T14–T32), and are required to involve a hospital stay of at least two days. The treatment date is the date of the first qualifying hospital admission. Treatment status switches from zero to one in the interval containing that admission and remains equal to one thereafter. Treatment cohorts are defined by the SHARE wave in which the first qualifying shock occurs. We exclude Wave 3, as in the main analysis, and the transition from wave 2 to wave 4 is treated as one event-time step.

Several restrictions are imposed to isolate plausibly unanticipated first health shocks. First, individuals must be untreated in their first observed SHARE wave and subsequently experience a qualifying shock. Second, we exclude individuals with any qualifying cancer, cardiovascular, or injury diagnosis during the five years preceding the beginning of their first SHARE observation. Third, we retain only individuals aged 50–80 in the wave of the health shock. We also require the first observed treatment to occur within the permissible calendar window for the relevant SHARE wave, rather than before the official start of that wave’s observation period. 

We only retain the individual’s earliest qualifying type of health shock. When individuals experience different types of shocks, we exclude observations contaminated by a second shock and assign the individual to the type associated with the earliest treatment date. For cardiovascular and injury shocks, observations from a second qualifying event of the same type onward are also excluded. In the cardiovascular sample, we further exclude individuals with substantial pre-treatment cardiovascular risk. Specifically, we construct a CHA2DS2-VASc score from diagnoses recorded before the treatment interval and the respondent’s age. The score assigns points for prior heart failure, hypertension, diabetes, vascular disease, stroke, transient ischemic attack or thromboembolism, and older age. 

The time-varying covariates are birth year, educational attainment measured in months, and individual income. To avoid conditioning on variables that may themselves respond to the health shock, education, and income are fixed at their values in the SHARE wave immediately preceding treatment for the treatment and post-treatment periods. 

\textbf{Outcomes}

The outcome is the stated survival expectation, the same outcome as in the main analysis. Respondents report their probability, on a scale from zero to 100, of surviving to a specified target age. Refusals, “don’t know” responses, and other negative response codes are treated as missing. The registry estimates are therefore in percentage points and in the same units as the causal estimates in the Main Estimates subsection.

The analyses use an imputed version of the outcome. Within each sex-specific sample, missing outcomes are interpolated linearly within individuals as a function of time relative to treatment. Imputation is conducted separately for the pre-treatment and post-treatment portions of an individual’s panel, so values are never interpolated across the health shock. We impute at most one missing observation and only when the individual has at least two observed outcome values at distinct dates on the same side of treatment. Observations that remain missing after this procedure are excluded. 

\subsubsection{Descriptives}

Table \ref{tab:sumstats_le} shows the distribution of health shocks and the number of individuals per gender in the analytical sample. For men, the distribution across the three types of shock (cancer, cardiovascular disease and injury) is relatively even. Women experience relatively fewer cardiovascular events and more injuries. The reported $p$-value tests the null hypothesis that the distribution across the three groups is the same for men and women, and that null is rejected ($p=0.0009$). The mix of shocks differs by gender, so these estimates check the treatment measure rather than the gender comparison.

\begin{table}[ht]
\centering
\caption{Distribution of health shocks and number of individuals per gender, survival expectation analytical sample.}
\label{tab:sumstats_le}
\begin{tabular}{lccc}
 \hline
 & Men & Women & p-value \\ 
 \hline
 Cancer & 33.61\% & 37.41\% & \\ 
 CVD & 30.33\% & 12.24\% & \\ 
 Injury & 36.07\% & 50.34\% & \\ 
  & 100\% & 100\% & 9e-04 \\ 
 Nr. unique individuals & 122 & 147 & \\ 
  \hline
\end{tabular}
\end{table}

Table \ref{tab:pre_post} reports raw pre- and post-shock means of the outcome. Women's survival expectations are 3.33 percentage points lower after the health shock, and men's are 2.63 points higher. Neither difference is statistically significant ($t=-1.28$, $p=0.20$ for women; $t=0.87$, $p=0.38$ for men).

\begin{table}
\caption{Pre-post comparison of raw data.}
\label{tab:pre_post}
\centering
\begin{tabular}[t]{lcccccccc}
\toprule
 & Mean pre-shock & Mean post-shock & n Post & n Pre & t-stat & p-value & Difference\\
\midrule
\multicolumn{8}{l}{\textit{Survival expectation}} \\
Women & 74.93 & 71.60 & 233 & 207 & -1.28 & 0.20 & -3.33\\
Men & 67.54 & 70.17 & 167 & 188 & 0.87 & 0.38 & 2.63\\
\bottomrule
\end{tabular}
\end{table}

Table \ref{tab:overreporting_le} reports the concordance between registry records and self-reported health shocks in the analytical sample. We omit injuries because SHARE does not contain a directly comparable measure. For cancer, the two sources agree for approximately three-quarters of men (46.6\% with no shock in either source plus 33.1\% with a shock in both) and for up to three-quarters of women (<50\% + <25\%). For cardiovascular disease, the corresponding shares are approximately 80\% for men (41.5\% + 37.7\%) and up to 90\% for women (<45\% + <45\%). Survey-only reporting is rare: at most 7.5\% report a health shock in SHARE without a corresponding registry record, possibly reflecting differences in variable definitions. Registry-only cases are more common, suggesting some underreporting in SHARE. This pattern seems more pronounced among women: up to 25\% of women with registry-recorded cancer and up to 15\% with registry-recorded cardiovascular disease do not report the condition in SHARE, compared with 15.3\% and 13.2\% among men. Such discrepancies may reflect reluctance to disclose sensitive health information, as well as differences in recall or classification.

\begin{table}
\caption{Agreement in health-shock classification between the Danish registry and SHARE data (cancer and cardiovascular disease), analytical sample. Approximate percentages are given due to confidentiality.}
\label{tab:overreporting_le}
\centering
\begin{tabular}[t]{lcccc}
\toprule
   & No shock in either source & SHARE only & Registry only & Shock in both sources \\
\midrule
\textit{Women} & & & & \\
Cancer & <50\% & <5\% & <25\% & <25\% \\
CVD & <45\% & <5\% & <15\% & <45\% \\ \midrule
\textit{Men} & & & & \\
Cancer & 46.6\% & 5.1\% & 15.3\% & 33.1\% \\
CVD & 41.5\% & 7.5\% & 13.2\% & 37.7\% \\
\bottomrule
\end{tabular}
\end{table}

\subsection{Results}
We estimate group-time average treatment effects using the approach of \citet{CallawaySantAnna2021}, which accommodates staggered treatment adoption and heterogeneous treatment effects across cohorts and over time. This framework allows us to move beyond the raw before–after comparisons reported in Table~\ref{tab:pre_post}.

Table~\ref{tab:cs_overall} reports the overall ATT by gender. For women the estimate is $-9.88$ percentage points (standard error 7.37), with a 95 percent confidence interval of $[-24.33, 4.57]$ and a $p$-value of 0.18. For men the estimate is $-4.87$ (standard error 7.81), with a 95 percent confidence interval of $[-20.18, 10.44]$ and a $p$-value of 0.53. Both estimates are negative, and neither is statistically significant at conventional levels. The analytical sample contains 122 men and 147 women, and the confidence intervals are correspondingly wide. Both confidence intervals contain the corresponding estimates in the Main Estimates subsection, and with fewer than 150 individuals per gender the exercise cannot distinguish them from zero.

\begin{table}[ht]
\centering
\caption{Overall ATT estimates with CS.} 
\label{tab:cs_overall}
\begin{tabular}{lccccc}
 \hline
& Estimate & Std. error & CI low & CI high & p-value \\ 
 \hline
 Survival expectation & & & & & \\ 
 Women - Overall ATT & -9.88 & 7.37 & -24.33 & 4.57 & 0.18 \\ 
 Men - Overall ATT & -4.87 & 7.81 & -20.18 & 10.44 & 0.53 \\ 
  \hline
\end{tabular}
\end{table}

\clearpage

\end{document}